\documentclass[a4paper,fleqn]{cas-dc}

\usepackage[numbers,square,sort&compress]{natbib}
\usepackage{color,array,amsthm}
\usepackage{graphicx}
\usepackage{amsfonts,amssymb}
\usepackage{graphicx}
\usepackage{subcaption}
\usepackage{booktabs}
\usepackage{array}
\usepackage{amsmath}
\usepackage{graphicx}
\usepackage{multirow}
\usepackage{makecell}
\def\tsc#1{\csdef{#1}{\textsc{\lowercase{#1}}\xspace}}
\tsc{WGM}
\tsc{QE}

\begin{document}
\let\WriteBookmarks\relax
\def\floatpagepagefraction{1}
\def\textpagefraction{.001}

\shorttitle{3D Map-Aided Multipath Error Mitigation}    

\shortauthors{}  

\title [mode = title]{3D Material Map-Aided Multipath Error Mitigation for Urban GNSS}

\author{Shiyao Lv}[orcid=0009-0008-3345-614X]
\credit{Methodology, Software, Data curation,
Writing - original draft}

\author{Xin Zhang}
\cormark[1]
\ead{xin.zhang@sjtu.edu.cn}
\credit{Methodology, Resources, Investigation,
Supervision, Writing - review \& editing}

\author{Xingqun Zhan}
\credit{Methodology, Supervision,
Writing - review \& editing}

\affiliation{
    organization={School of Aeronautics and Astronautics,
                  Shanghai Jiao Tong University},
    city={Shanghai},
    postcode={200240},
    country={China}
}

\cortext[1]{Corresponding author}



%


\begin{abstract}
Global navigation satellite system (GNSS) positioning remains challenged in urban canyons due to multipath and non-line-of-sight (NLOS) reception. Existing methods based on three-dimensional map-assisted (3DMA) ray tracing often use predicted propagation geometry to exclude or downweight abnormal measurements. However, such predictions are highly dependent on map accuracy, and signal selection alone cannot fully describe the ranging errors caused by multipath. To address this problem, this paper proposes a 3DMA framework incorporating material semantics and map uncertainty for urban GNSS navigation. Camera-based reconstruction and material segmentation provide a probabilistic representation of building surface materials and vegetation. Ray tracing and Fresnel-zone analysis are used to characterize diffraction, vegetation attenuation as well as reflection and line-of-sight (LOS).  A first-order Markov model refines propagation-state probabilities across consecutive epochs. 
These probabilities and material information guide a Student's-$t$ mixture model for heavy-tailed errors. A joint likelihood is then constructed for double-differenced (DD) observations to account for correlations induced by shared reference satellites. Finally, navigation states and map perturbations are  jointly estimated by marginalizing out material uncertainties. Three real-vehicle experiments were conducted in Shanghai to validate this method. The results show improved positioning accuracy, with up to a 75.2 \% reduction in three-dimensional root-mean-square error (RMSE) relative to prior estimates.
\end{abstract}





\maketitle

\section{INTRODUCTION}
GNSS provides absolute positioning for autonomous systems such as smart vehicles and low-altitude aircraft~\cite{siemuri2022review}. However, in urban canyons, diffraction, vegetation attenuation as well as building obstructions and reflections  will introduce significant multipath and NLOS errors~\cite{Li2023MultiGNSSFusion,li2024multipath}. Many studies show that urban multipath causes significant variations in path delay, power, and Doppler shift and often produces non-Gaussian, heavy-tailed observation errors. In severe cases, these effects may result in positioning errors of tens of meters~\cite{pfeifer2019mixture,li2024multipath}. Although real-time kinematic (RTK) processing uses double-differenced GNSS observations to remove common satellite and receiver clock terms and reduce baseline-correlated atmospheric errors, local propagation errors are generally not shared by rover and base and therefore remain in double differences~\cite{wang2025cooperative}.

3DMA GNSS uses environmental geometry to analyze satellite signal propagation~\cite{ng2021rtk}. Ray tracing determines signal visibility from the geometry among the satellite, receiver, and surrounding obstacles. It provides a physically interpretable basis for analyzing and mitigating urban GNSS errors~\cite{kbayer2018nlos,lyu2023raytracing}. However, deterministic geometry alone is insufficient to characterize complex urban propagation. First, different propagation mechanisms have different observable characteristics. In particular, building-edge diffraction and specular reflection differ generally in propagation geometry, signal attenuation, and ranging bias. Zhang and Hsu~\cite{zhang2021diffraction} showed that diffraction effects are closely related to Fresnel-zone obstruction and the satellite--building-edge--receiver geometry, indicating that diffracted and reflected signals should not be treated using identical error models. Second, propagation characteristics are also strongly dependent on surface materials. Previous studies have investigated the effects of construction materials on GNSS signal propagation \cite{yi2012materials}. Material-dependent electromagnetic properties have also been incorporated into 3D ray-tracing models to estimate reflected signals \cite{icking2022multipath}. This suggests that geometric boundaries alone are insufficient. Material information is also required to describe reflection and attenuation more accurately.

Robust ray tracing also faces challenges arising from 3D map uncertainties. Existing approaches commonly rely on preconstructed urban models~\cite{ng2021rtk,groves2019part1} or light detection and ranging (LiDAR)-based mapping~\cite{wen2020gnsslidar}. Preconstructed maps from publicly available mapping platforms update their imagery at different timescales, ranging from weeks (e.g., ArcGIS World Imagery) to years (e.g., Google Earth). These update schedules may not represent recent changes in trees, canopies, temporary structures, or building facades. In contrast, in-vehicle camera images can provide geometric, semantic, and surface material information through multi-view 3D reconstruction and semantic/material segmentation~\cite{schoenberger2016sfm,liang2022material}. This justifies frequent map updates and material identification using cameras. Meanwhile, both preconstructed and locally real-time reconstructed 3D maps inevitably contain uncertainties in surface boundaries, normals, material classes, and coordinate registration~\cite{groves2019part2,icking2022multipath}. Such uncertainties directly affect the determination of reflection, diffraction, and blockage. Therefore, this work propagates geometric and semantic map uncertainty into the subsequent inference of signal propagation states.

An inertial navigation system (INS) provides continuous relative motion information. Its integration with GNSS is widely used to  improve positioning accuracy and continuity in urban environments ~\cite{Chi2023GICILIB}. However, it cannot eliminate abnormal GNSS measurements caused by reflection, diffraction, and blockage. Therefore, existing robust GNSS and GNSS/INS methods often use observation downweighting~\cite{wang2025cooperative} or non-Gaussian models such as Gaussian mixture models (GMMs)~\cite{wen2020gnsslidar} and Student's-$t$ distributions~\cite{cheng2022student}. These methods mainly rely on residual statistics. They rarely use the physical mechanisms behind the measurement errors. Since reflection, diffraction, and vegetation blockage exhibit different error characteristics, this work models urban GNSS heavy-tailed errors using propagation-state-conditioned distributions.

This paper proposes a probabilistic modeling and robust positioning framework for heavy-tailed urban GNSS multipath errors. The framework transfers environmental uncertainty and propagation-state uncertainty to a tightly coupled GNSS/INS estimator. 

The main contributions of this work are summarized as follows:
\begin{enumerate}
\item \textbf{3D Map Construction with Geometric and Material Uncertainty.}
To address the challenges of reconstructing texture-poor facades and classifying reflective surfaces, we construct a probabilistic 3D material map through hierarchical semantic–material segmentation with 3D reconstruction, integrating geometry, material semantics, and geometric uncertainty to support propagation
inference.
\item \textbf{Propagation-state modeling and temporal inference.}
To address limitations in jointly modeling reflection, diffraction, and vegetation obstruction, we develop a ray-tracing-based method to distinguish four dominant propagation states (L, LD, D, and R) (Fig.~\ref{fig:propagation_states}), while identifying coexisting reflections and vegetation obstruction. A first-order Markov model refines the state probabilities across consecutive epochs.
\item \textbf{Propagation-conditioned non-Gaussian modeling for heavy-tailed error mitigation.}
To address the limited consideration of physical propagation mechanisms in existing robust error models, we develop a propagation conditioned Student's-t mixture model that integrates propagation-state-dependent error statistics, material-dependent reflection losses, and vegetation attenuation. A joint double-difference likelihood models correlations from shared reference satellites, convolved by the additional modeling of material and propagation-state. The resulting likelihood is incorporated into a sliding-window factor graph for joint estimation of navigation states and map perturbations.

\end{enumerate}

The remainder of this paper is organized as follows. Section \ref{RELATED WORK} reviews related work, Section \ref{SYSTEM OVERVIEW}  outlines the system overview, and Section \ref{sec:proposed_method} presents the methodology. Section \ref{Experimental} reports the experiments and results, followed by conclusions in Section \ref{CONCLUSION}.

\begin{figure*}
\centerline{\includegraphics[width=40pc]{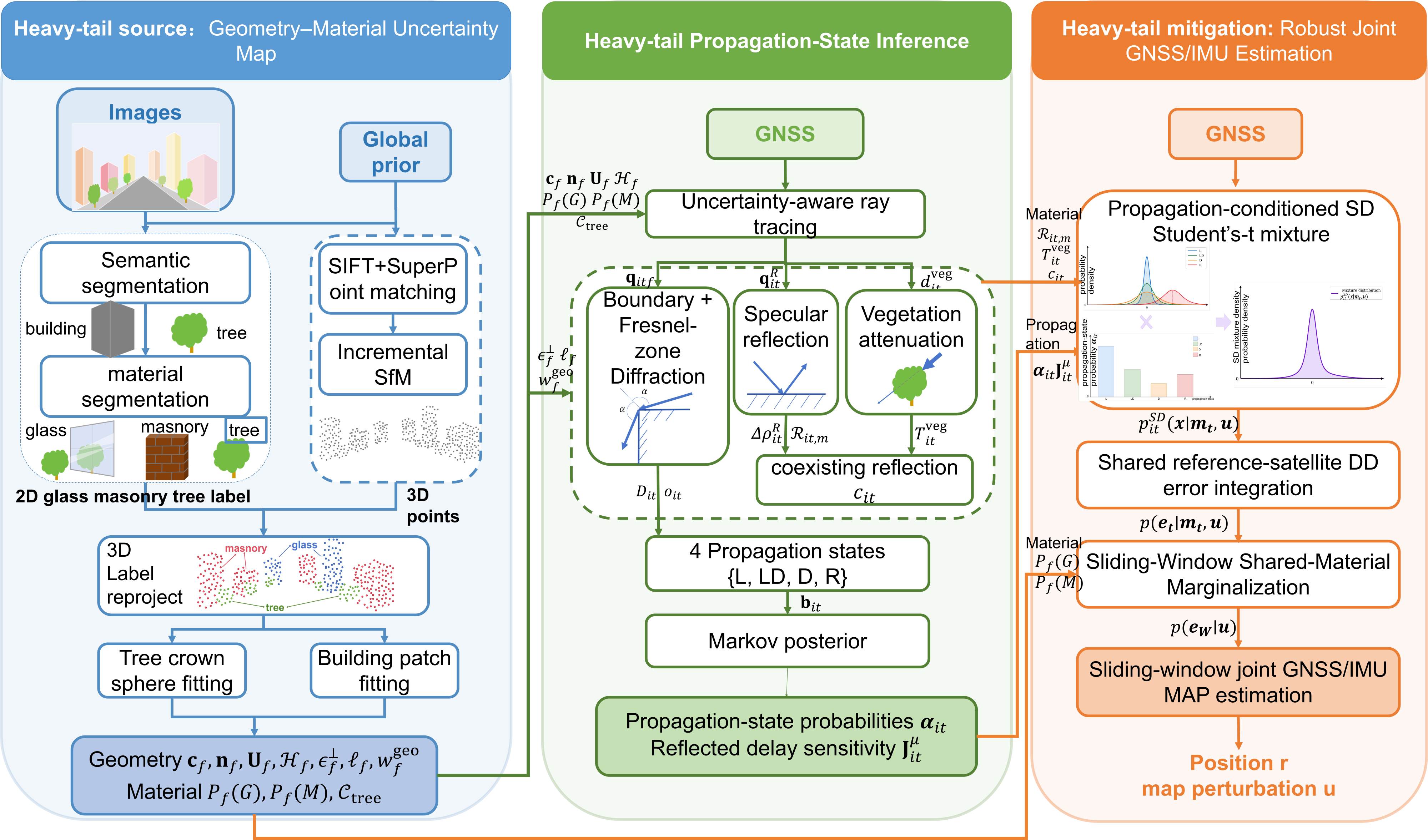}}
\caption{Framework architecture}
\label{overview}
\end{figure*}

\section{RELATED WORK}\label{RELATED WORK}
\subsection{3D Reconstruction and Scattering Material Segmentation}

The key to successful ray tracing lies in the accuracy of 3D reconstruction.
Visual 3D reconstruction is generally divided into sparse and dense reconstruction. Sparse reconstruction is mainly based on the Structure-from-Motion (SfM) framework \cite{schoenberger2016sfm}, including feature extraction, such as SIFT \cite{lowe2004sift} and SuperPoint \cite{detone2018superpoint}; cross-view feature matching, such as SuperGlue \cite{sarlin2020superglue}; and learning-based methods that directly establish image correspondences, such as MASt3R \cite{leroy2024mast3r}. Dense reconstruction further recovers detailed scene geometry, including COLMAP-MVS \cite{schoenberger2016mvs},  3D Gaussian Splatting (3DGS) \cite{kerbl2023gaussians} and so on.

However, the scattering properties of the reconstructed surfaces and corners are often inadvertently overlooked, which can cause existing ray-tracing algorithms to fail in real GNSS multipath mitigation campaigns. An enlightening solution is to infer the type of materials through semantic segmentation. Existing general semantic segmentation methods can be broadly divided into convolutional neural network (CNN)-based and Transformer-based approaches, including DeepLabv3+ \cite{chen2018deeplab}, SegFormer \cite{xie2021segformer}, Mask2Former \cite{cheng2022mask2former} and so on. For urban building scenes, material segmentation aims to distinguish typical urban environmental materials, such as glass and masonry. Representative studies address building facade materials, multimodal material segmentation, and road-scene material parsing, such as BFMS and RMSNet \cite{xie2025bfms,cai2022rmsnet}. Dense material segmentation datasets have also been developed to support training and evaluation \cite{upchurch2022dms}. In GNSS multipath-inducing environments, however, material segmentation often boils down to a limited and fixed set of materials which existing datasets and classifiers have not been designed to tell the difference in good shape. As a typical example, glass curtain walls often have weak textures, which can affect feature matching and 3D reconstruction. Their strong reflections may also cause confusion between glass facades and sky regions during material segmentation. To address these challenges, we combine SIFT and SuperPoint features to improve reconstruction in texture-poor regions and adopt hierarchical semantic-material segmentation to identify vegetation and distinguish glass and masonry in buildings.

\subsection{Ray Tracing with Combined Scattering Modeling}

In 3DMA GNSS, ray tracing (RT) is used to model the geometric interactions between satellite signals and the surrounding built environment. Studies have employed 3D building models to characterize reflection paths and estimate NLOS excess path lengths \cite{li2024multipath,icking2022multipath}. These geometric predictions have been applied to NLOS bias correction and map-aided GNSS positioning \cite{ng2021rtk,kbayer2018nlos}. More recently, computationally efficient RT methods have been developed for large-scale reflecting surfaces \cite{lyu2023raytracing}. LiDAR-assisted GNSS methods have also been investigated to improve positioning under complex urban propagation conditions \cite{wen2020gnsslidar}.

In addition to reflection, building-edge diffraction is another important propagation mechanism that can contribute to heavy-tailed GNSS ranging errors in urban environments. Research on GNSS diffraction has gradually progressed from signal identification and downweighting toward quantitative error modeling and correction. Early work by Brunner \emph{et al.} developed a stochastic diffraction model to explain diffraction effects in GPS measurements \cite{brunner1999sigma}. Zhang and Hsu subsequently evaluated the diffraction model based on the geometry of the building edges and predicted the signal attenuation and pseudorange errors caused by diffraction \cite{zhang2021diffraction}. Xi \emph{et al.} proposed an adaptive elevation mask to filter out carrier phase observations affected by diffraction \cite{xi2023oaem}. More recently, numerical modeling has been used to investigate the relationship between obstruction geometry and carrier phase diffraction errors, providing a basis for quantitative error prediction and correction \cite{xi2025diffraction}. However, existing studies remain limited in modeling the combined effects of reflection, diffraction, and vegetation obstruction, particularly when multiple propagation components coexist.

\subsection{Non-Gaussian Error Modeling and Robust Estimation for Urban GNSS}

Multipath and NLOS errors in urban environments commonly exhibit bias, asymmetry, multimodality, and heavy tails. Consequently, their statistical characteristics are difficult to represent using a single Gaussian distribution \cite{chen2018multipath}. Existing research has primarily explored two approaches: non-Gaussian probability modeling and robust state estimation.
The former employs Gamma distributions \cite{chen2018multipath}, Gaussian mixture models (GMMs) ~\cite{wen2020gnsslidar}, and Student's-$t$ \cite{cheng2022student} distributions to characterize GNSS error statistics. 
The latter incorporates adaptive covariance estimation \cite{watsonCovarianceAdaptation}, and mixture-based likelihoods \cite{pfeifer2018selftuning} into robust filtering and factor-graph optimization. Pfeifer and Protzel introduced self-tuning mixture models for robust graph-based sensor fusion \cite{pfeifer2018selftuning}, while Watson \emph{et al.} proposed parameterized priors and residual clustering to adapt measurement error covariances \cite{watsonCovarianceAdaptation}. These methods improve robustness against anomalous observations, but generally rely on residual statistics without explicitly distinguishing the underlying GNSS propagation mechanisms.

\section{SYSTEM OVERVIEW}\label{SYSTEM OVERVIEW}

The proposed framework consists of three stages for identifying and mitigating multipath errors according to their propagation sources and states, as illustrated in Fig. \ref{overview}.

In the first stage, a material-aware 3D map is constructed from camera images and prior position from tightly coupled GNSS/INS integration. Considering material-related  reflections, visual 3D reconstruction and semantic material segmentation are performed. The 2D semantic labels are then transferred to the reconstructed point cloud through 2D-to-3D projection. And sphere fitting is used for tree crown modeling. Planar fitting is subsequently applied to generate a 3D patch map containing geometric and material information for buildings. 

In the second stage, ray tracing and Fresnel-zone analysis are employed to identify four signal propagation states: L (LOS only), LD (coexisting LOS and diffraction), D (diffraction-dominated), and R (reflection-dominated). The effects of vegetation blockage and coexisting reflection are also considered. A first-order Markov model is then introduced to estimate temporally consistent propagation-state weights. Furthermore, geometric map uncertainty is incorporated to evaluate the sensitivity of the reflected code error to shared map perturbations.

In the third stage, propagation probabilities are used to weight Student's-$t$ error distributions. Their parameters reflect different signal propagation states. The reference satellite error is integrated out to construct a correlated DD likelihood. Observations of the same reflecting surface share a common material variable across the sliding window. These material variables are jointly marginalized to obtain the window-level likelihood. Finally, this likelihood is combined with IMU, carrier-phase, and Doppler factors to jointly estimate navigation states and the map perturbation.

\section{THE METHODOLOGIES}\label{sec:proposed_method}

The methodology connects environmental mapping, propagation-state inference, and robust GNSS/INS estimation. The first stage constructs tree-crown spheres and finite building patches with material and geometric uncertainty information. In the second stage, ray tracing is used to identify four signal propagation states, and a first-order Markov model reduces sudden state changes near uncertain building boundaries. The third stage uses propagation-state weights to build a correlated heavy-tailed observation likelihood for navigation optimization.

Throughout this section, subscripts $i$, $t$, $f$,
$a$, and $m$ denote the satellite, epoch, building
patch, reflection candidate, and material class,
respectively. The function $f(a)$ identifies the
building patch of reflection candidate $a$.
The superscript $k\in\{L,LD,D,R\}$ denotes the
propagation state, while $\mathrm{SD}$,
$\mathrm{geo}$, and $\mathrm{veg}$ indicate
the type of quantity.

\subsection{3D Propagation Map With Geometry and Material Information}\label{subsec:map}

The propagation map represents each building facade using finite surface patches. Texture-poor glass curtain walls often provide few stable matches with SIFT features \cite{lowe2004sift}. In contrast, corners and surface patterns on masonry facades provide richer geometric information. To exploit these complementary properties, according to previous research \cite{lv2025camera3dma}, we combine SIFT features with learned SuperPoint features \cite{detone2018superpoint} through orthogonal feature fusion. After feature matching and geometric verification, incremental SfM recovers camera poses and sparse 3D points \cite{schoenberger2016sfm}. Local reconstructions are aligned to an absolute coordinate system by prior position from tightly coupled GNSS/INS integration before material association and surface fitting.

Reflections of the sky and nearby objects may complicate the classification of glass facades. We use a two-stage semantic segmentation scheme. A scene branch estimates the building and vegetation region. Conditioned on the building region, a material branch distinguishes glass-type surfaces (including glass and metal curtain walls) from masonry-type surfaces ( including brick, stone, and concrete). The material branch is first trained on KITTI material data and then refined using images from non-test areas of Lujiazui. We retain the building and material scores to reduce confusion with sky and road regions while preserving material uncertainty near reflective surfaces and building edges.

The two-stage segmentation assigns each pixel $\mathbf{x}$ in image $n$ a discrete class label $y_n(\mathbf{x})\in\{G,M,\mathrm{Tr}\}$. Building pixels are classified as glass-type ($G$) or masonry-type ($M$), while tree regions are labeled as $\mathrm{Tr}$.

The incremental SfM transfers image pixels to reconstructed 3D points. Tree regions are generally easier to identify in 2D images due to their distinctive visual features. Their semantic labels can be transferred to 3D points with fewer classification errors. We then model each tree crown as a sphere. Differently, building materials are more difficult to distinguish due to mixed surface materials and view-dependent reflections. We thus combine multi-view observations to estimate material uncertainty for building points.

For a 3D point $\mathbf{X}_j$, let $\mathcal{V}_j$ denote the images in which it is observed, and let $\mathbf{x}_{nj}$ be its corresponding pixel. The class observations are accumulated as
\begin{equation}\label{eq:point_counts}
 n_{j,c}=\sum_{n\in\mathcal{V}_j}
 \mathbb{I}\!\left[y_n(\mathbf{x}_{nj})=c\right],
 \quad c\in\{G,M\},
\end{equation}
where $\mathbb{I}[\cdot]$ is the indicator function.

The 3D points including material are then grouped into voxels. For each voxel $z$, the class counts $N_{z,c}$ are obtained by summing $n_{j,c}$ over all points within the voxel. The observed class frequencies $\theta_{z,c}$ are
\begin{equation}\label{eq:voxel_frequency}
 \theta_{z,c}=\frac{N_{z,c}}{N_z},\qquad
 N_z=\sum_{c\in\{G,M\}}N_{z,c}.
\end{equation}
These frequencies combine material evidence from multiple points and views.

Adjacent building voxels with consistent local normals are grouped into finite surface patches. Let $\mathcal{Z}_f$ denote the voxel set of patch $f$. Its mean class frequency $\bar\theta_{f,c}$ is
\begin{equation}\label{eq:patch_frequency}
 \bar\theta_{f,c}=\frac{1}{|\mathcal{Z}_f|}
 \sum_{z\in\mathcal{Z}_f}\theta_{z,c}.
\end{equation}
The reflection model uses the two building material classes. Their normalized patch probabilities are
\begin{equation}\label{eq:patch_material}
\begin{aligned}
 P_f(G)&=\frac{\bar\theta_{f,G}}
 {\bar\theta_{f,G}+\bar\theta_{f,M}},\\
 P_f(M)&=\frac{\bar\theta_{f,M}}
 {\bar\theta_{f,G}+\bar\theta_{f,M}}.
\end{aligned}
\end{equation}
$ P_f(G)$ and $ P_f(M)$ represent the normalized semantic support weights. They will be used in ray-tracing and sliding-window shared-material marginalization in \eqref{eq:window_dd_density}.

A plane is fitted to the 3D points of each patch. The fitted representation contains the center $\mathbf{c}_f$, unit normal $\mathbf{n}_f$, orthonormal in-plane basis $\mathbf{U}_f\in\mathbb{R}^{3\times2}$, and finite 2-D boundary $\mathcal{H}_f$. Let $\mathbf{X}_{f,j}$ and $\mathbf{X}_{f,h}$ denote the $j$-th and $h$-th reconstructed 3D points assigned to patch $f$, respectively, where $j$ and $h$ are distinct point indices, and let $N_f$ denote the number of points in the patch. The root-mean-square (RMS) point-to-plane residual defines the normal-distance support scale $\epsilon_f^\perp$, given by
\begin{equation}\label{eq:normal_scale}
\epsilon_f^\perp=\left[\frac{1}{N_f}
\sum_{j=1}^{N_f}\bigl(\mathbf{n}_f^{\mathsf T}
(\mathbf{X}_{f,j}-\mathbf{c}_f)\bigr)^2\right]^{1/2}.
\end{equation}
$\epsilon_f^\perp$ indicates the degree of dispersion of the reconstructed points around the fitted plane and controls the tolerance for deviations in the normal direction.
Next, to characterize the planar point sparsity of each patch, we define the boundary support scale $\ell_f$ using the median nearest-neighbor distance of the projected patch points:
\begin{equation}\label{eq:boundary_scale}
\ell_f=\operatorname*{median}_j\min_{h\ne j}
\left\|\mathbf{U}_f^{\mathsf T}
(\mathbf{X}_{f,j}-\mathbf{X}_{f,h})\right\|_2.
\end{equation}
$\ell_f$ represents the typical point spacing within patch $f$ and controls the tolerance near its boundary. 
The two scales provide a continuous geometric support score $w_f^{\mathrm{geo}}$ for a candidate point $\mathbf{q}$:
\begin{equation}\label{eq:geometric_support}
\begin{aligned}
 w_f^{\mathrm{geo}}(\mathbf{q})=\exp\!\bigg[&-\frac{1}{2}
 \left(\frac{d_f^\perp(\mathbf{q})}{\epsilon_f^\perp}\right)^2\\
 &-\frac{1}{2}\left(
 \frac{d_f^\partial(\mathbf{q})}{\ell_f}\right)^2\bigg].
\end{aligned}
\end{equation}
where $d_f^\perp(\mathbf{q})$ is the point-to-plane distance, $d_f^\partial(\mathbf{q})$ is measured from the projected point to $\mathcal{H}_f$ and is positive outside the finite patch. Thus, the boundary term penalizes candidate points beyond the reconstructed surface. $w_f^{\mathrm{geo}}$ will be used in \eqref{eq:coexist_candidate_score}.

\begin{figure}[pos=htbp]
  \centering
  \includegraphics[width=0.95\linewidth]{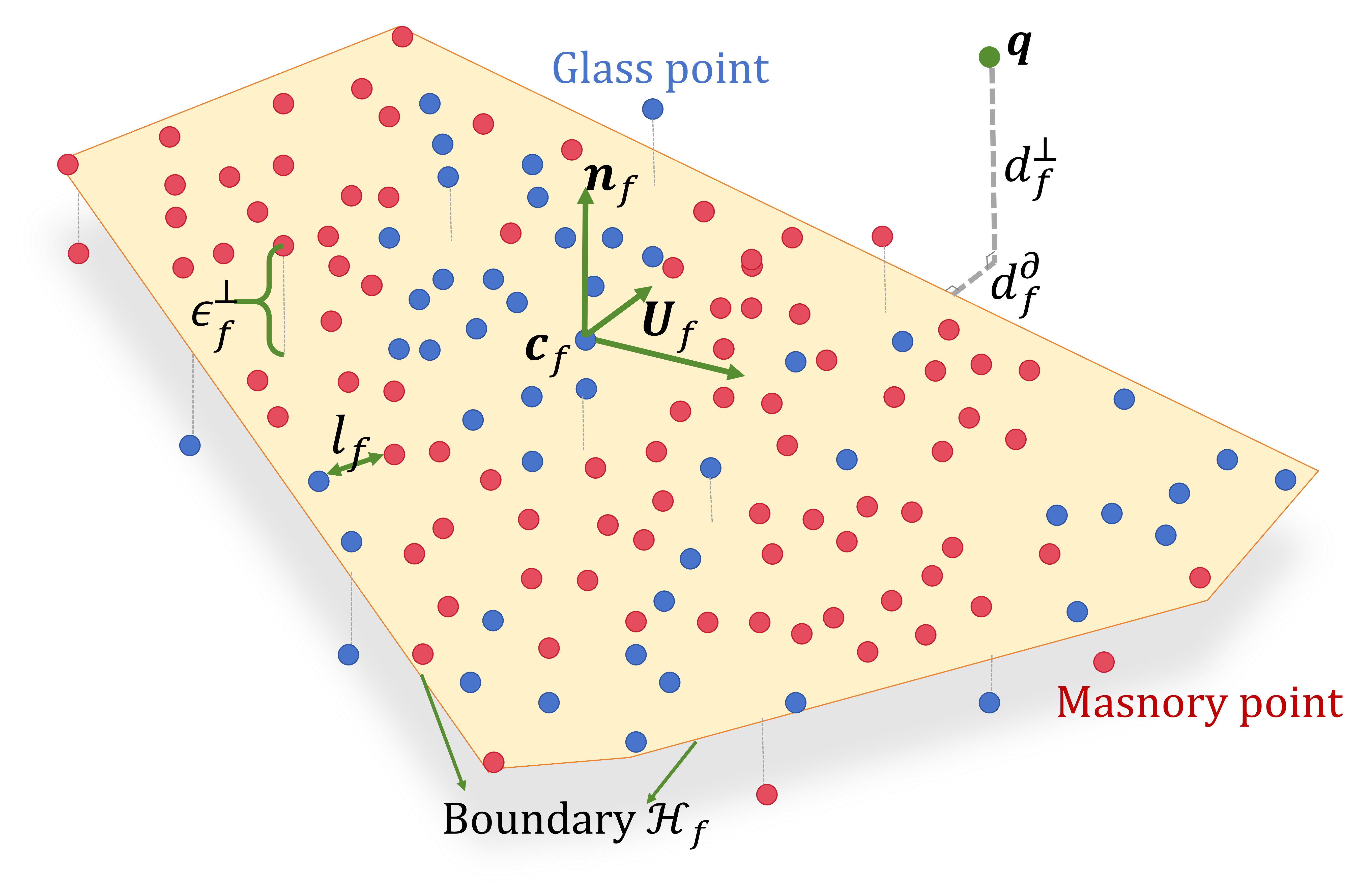}
  \caption{Illustration of the fitted building patch geometry
    and its uncertainty.}
  \label{fig:method A}
\end{figure}

The resulting propagation map is
\begin{equation}\label{eq:propagation_map}
\begin{aligned}
\mathcal{M}=\Big\{\big(&\mathbf{c}_f,\mathbf{n}_f,\mathbf{U}_f,\mathcal{H}_f,\\
&P_f(G),P_f(M),\epsilon_f^\perp,\ell_f,
w_f^{\mathrm{geo}}\big)\Big\}_f
\cup\mathcal{C}_{\mathrm{tree}},
\end{aligned}
\end{equation}
where $\mathcal{C}_{\mathrm{tree}}$ denotes the set of separately reconstructed tree crowns, approximated by spheres. The patch parameters support building-path tests and are illustrated in Fig. \ref{fig:method A}, whereas the canopy spheres support vegetation-path intersection tests in the next stage.

\subsection{Edge-Constrained Propagation-State Inference}\label{subsec:propagation}

\begin{figure*}[pos=tp]
    \centering
    \begin{minipage}[c]{0.18\textwidth}
        \centering
        \includegraphics[height=5cm]{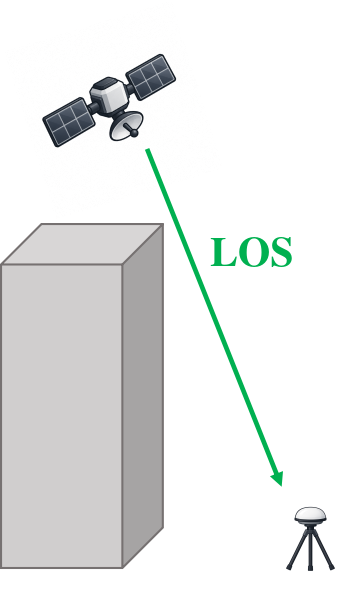}
        \par{\small (a) L}
    \end{minipage}
    \hspace{0mm}
    \begin{minipage}[c]{0.2\textwidth}
        \centering
        \includegraphics[height=5cm]{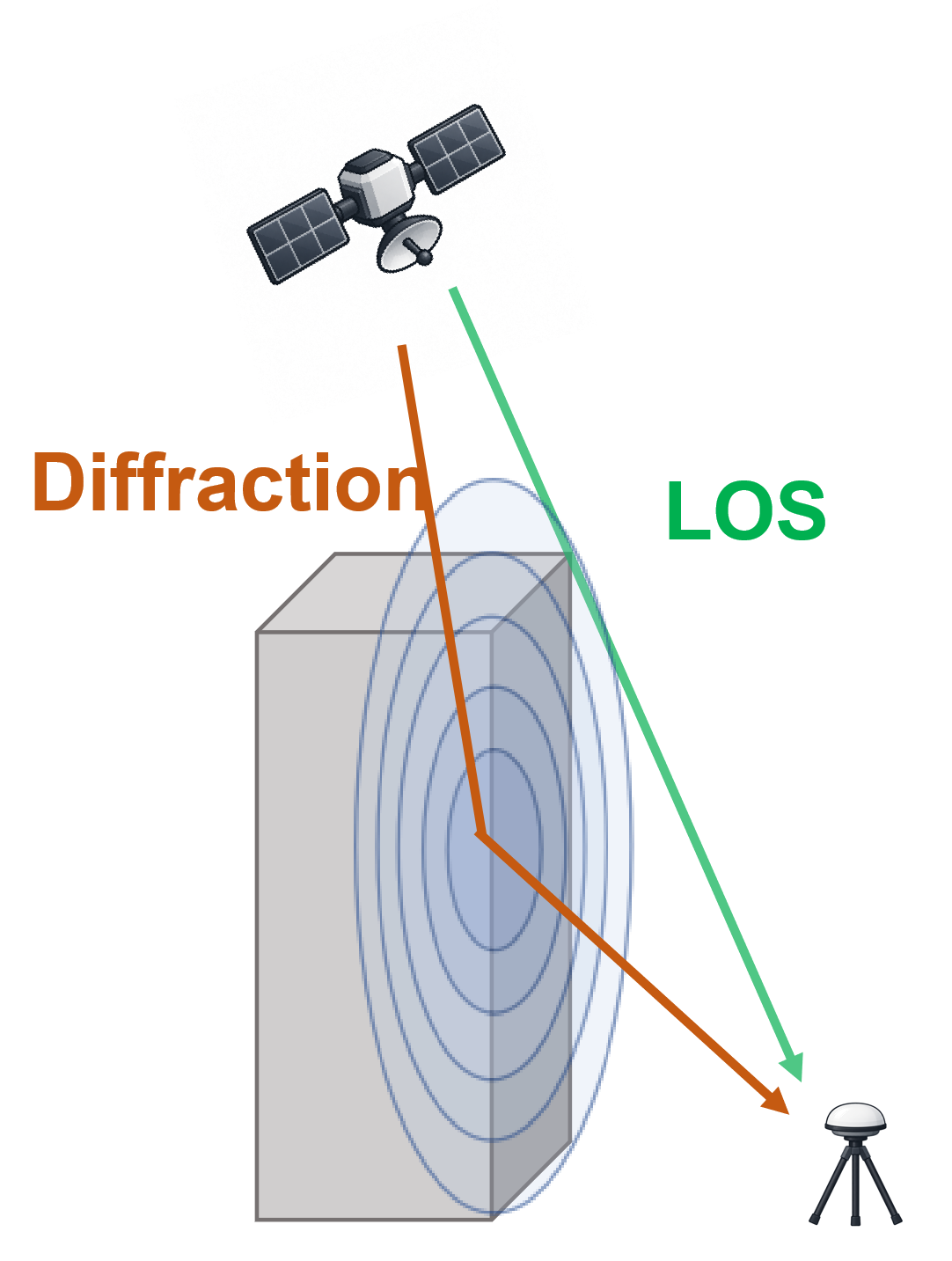}
        \par{\small (b) LD}
    \end{minipage}
    \hspace{0mm}
    \begin{minipage}[c]{0.18\textwidth}
        \centering
        \includegraphics[height=5cm]{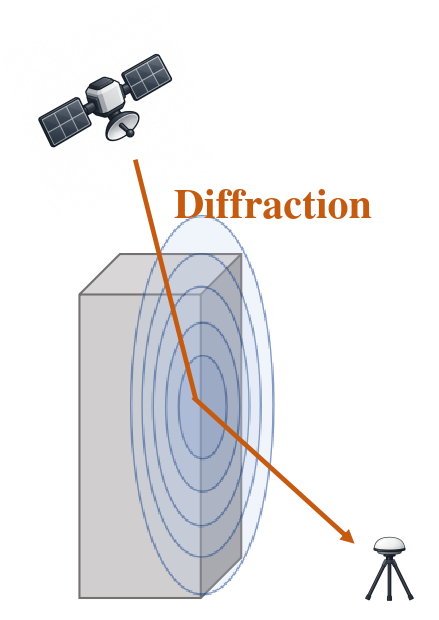}
        \par{\small (c) D}
    \end{minipage}
    \hspace{0mm}
    \begin{minipage}[c]{0.2\textwidth}
        \centering
        \includegraphics[height=5cm]{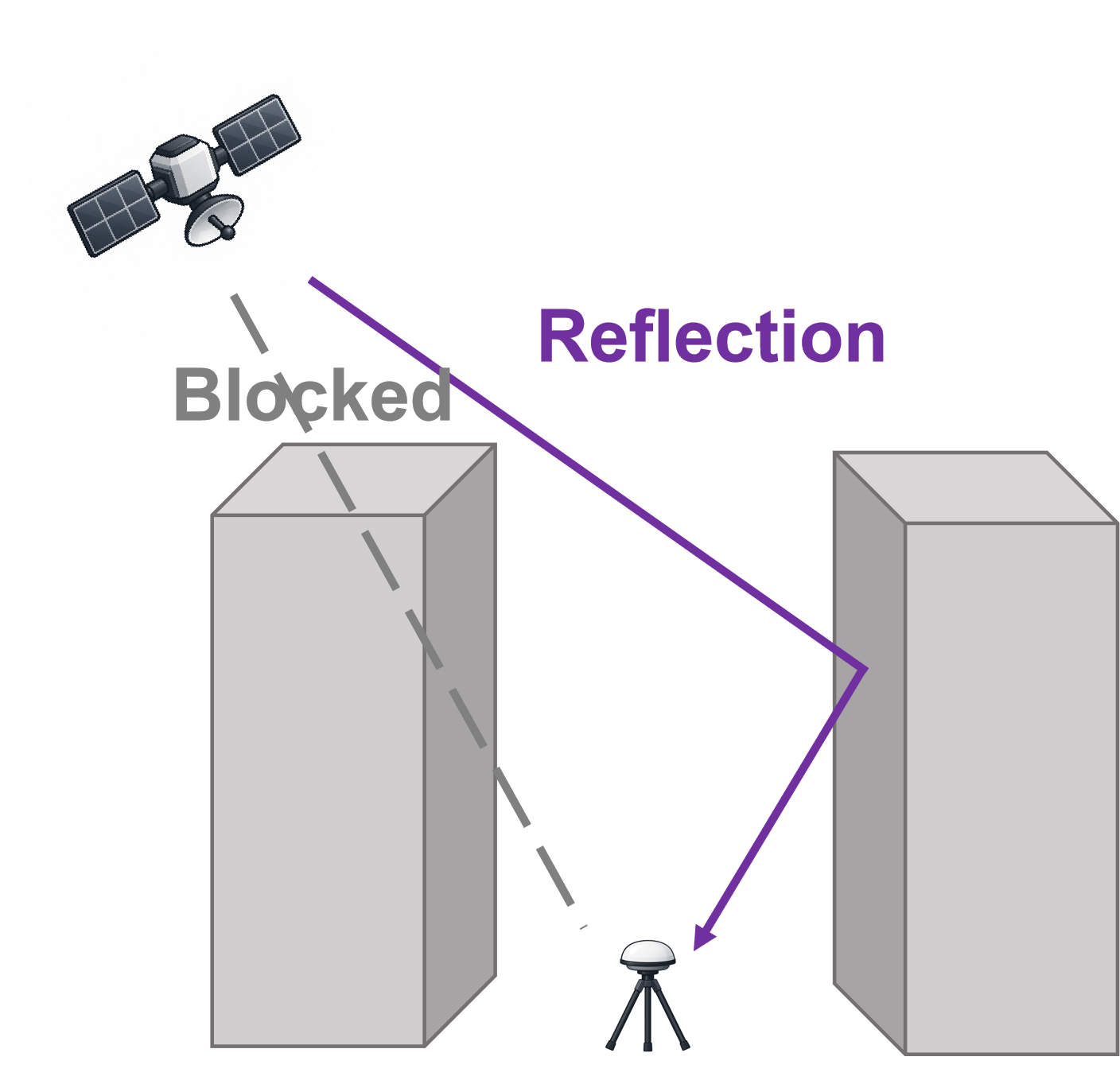}
        \par{\small (d) R}
    \end{minipage}

    \caption{Illustration of four GNSS signal
    propagation states:
    (a) LOS, (b) LD, (c) D, and (d) R.}
    \label{fig:propagation_states}
\end{figure*}

As a vehicle approaches a building edge, a satellite signal may change from direct-path dominance to an edge-affected condition and then to NLOS propagation. We represent this evolution using four dominant propagation states $\mathcal{K}=\{L,LD,D,R\}$ (Fig.~\ref{fig:propagation_states}): LOS dominance, coexistence of LOS and diffraction, NLOS diffraction dominance, and NLOS reflection dominance, respectively. Continuous edge evidence and a motion-dependent Markov model are used to infer the propagation-state probabilities. For propagation states $L$, $LD$, and $D$, coexisting reflected components are also considered. These combinations are treated as multipath propagation.

\subsubsection{Ray Tracing and Propagation Geometry.}\par
Ray tracing first tests direct-path blockage by building patches and identifies candidate reflection and edge-diffraction paths. For vegetation, each ray segment is intersected with the reconstructed canopy spheres, and the length inside their union gives the penetration depth.

Let $\mathbf{s}_{it}$ denote the position of satellite $i$ at epoch $t$ and $\mathbf{r}_t$ the prior receiver position. For patch $f$, the centroid $\mathbf{c}_f$, unit normal $\mathbf{n}_f$, tangent basis $\mathbf{U}_f$, and finite polygon $\mathcal{H}_f$ have been defined in Section~\ref{subsec:map}. We first obtain $\mathbf{q}_{itf}$ as the intersection of the satellite--receiver LOS with the patch $f$.

\subsubsection{Reflection}\par
Specular reflection paths are  found by the mirror-point method~\cite{li2024multipath}. Reflecting the satellite position about the supporting plane gives
\begin{equation}\label{eq:mirror_satellite}
\widetilde{\mathbf{s}}_{itf}
=\mathbf{s}_{it}-2\mathbf{n}_f\mathbf{n}_f^{\mathsf T}(\mathbf{s}_{it}-\mathbf{c}_f).
\end{equation}
The line from the prior receiver position to the mirrored satellite intersects the supporting plane at the candidate reflection point $\mathbf{q}_{it}^{R}$
\begin{equation}\label{eq:reflection_point}
\mathbf{q}_{it}^{R}
=\mathbf{r}_t+
\frac{\mathbf{n}_f^{\mathsf T}(\mathbf{c}_f-\mathbf{r}_t)}
{\mathbf{n}_f^{\mathsf T}(\widetilde{\mathbf{s}}_{itf}-\mathbf{r}_t)}
(\widetilde{\mathbf{s}}_{itf}-\mathbf{r}_t).
\end{equation}
Only candidate reflection points $\mathbf{q}_{it}^{R}$ within the patch boundary are considered valid. The excess propagation distance of this reflection candidate is
\begin{equation}\label{eq:reflection_excess}
\begin{aligned}
\Delta\rho_{it}^{R}={}&
\|\mathbf{s}_{it}-\mathbf{q}_{it}^{R}\|_2\\
&+\|\mathbf{q}_{it}^{R}-\mathbf{r}_t\|_2
-\|\mathbf{s}_{it}-\mathbf{r}_t\|_2.
\end{aligned}
\end{equation}
This excess distance provides the nominal reflection-dominated error in the subsequent observation model.

For each valid reflection candidate and material $m\in\{G,M\}$, the reflection strength depends on the incidence angle $\varphi_{it}$ relative to the patch normal and the complex relative permittivity $\varepsilon_m$. Following the electromagnetic material description of ITU-R P2040~\cite{iturp2040}, an equal-polarization approximation to the reflected power fraction $\mathcal{R}_{it,m}$ is
\begin{equation}\label{eq:reflection_power}
\begin{aligned}
 \mathcal{R}_{it,m}=\frac{1}{2}\bigl(&
 |\Gamma_{\mathrm{TE}}(\varepsilon_m,\varphi_{it})|^2\\
 &+|\Gamma_{\mathrm{TM}}(\varepsilon_m,\varphi_{it})|^2\bigr),
\end{aligned}
\end{equation}
where $\Gamma_{\mathrm{TE}}$ and $\Gamma_{\mathrm{TM}}$ are the transverse-electric (TE) and transverse-magnetic (TM) Fresnel reflection coefficients, respectively.

And for vegetation attenuation, let $d_{it}^{\mathrm{veg}}$ denote the penetration length through the union of the reconstructed tree-crown spheres. Using the modified exponential decay model described in ITU-R P833~\cite{iturp833}, the vegetation attenuation is
\begin{equation}\label{eq:vegetation_loss}
L_{it}^{\mathrm{veg}}
=A_{max}(\xi_i)\left[
1-\exp\left(
-\frac{\gamma^{\mathrm{veg}}(\xi_i)d_{it}^{\mathrm{veg}}}
{A_{max}(\xi_i)}
\right)\right],
\end{equation}
where $\xi_i$ denotes the carrier frequency of satellite $i$,
$A_{max}(\xi_i)$ is the maximum excess attenuation,
and $\gamma^{\mathrm{veg}}(\xi_i)$ is the initial
specific attenuation at frequency $\xi_i$. The corresponding retained power fraction is
\begin{equation}\label{eq:vegetation_power}
T_{it}^{\mathrm{veg}}
=10^{-L_{it}^{\mathrm{veg}}/10}.
\end{equation}

Based on the power fraction of material and vegetation above, we further consider the coexisting reflected components for $L$, $LD$, and $D$. These  are also considered as multipath. The coexisting reflection score $S_{it,m}^{R}$ will be used for determining coexisting reflected components 
\begin{equation}\label{eq:coexist_candidate_score}
S_{it,m}^{R}=
 w_{f}^{\mathrm{geo}}(\mathbf{q}_{it}^{R}) 
 \mathcal{R}_{it,m}
 T_{it}^{\mathrm{veg}},
\end{equation}
where $w_{f}^{\mathrm{geo}}(\mathbf{q}_{it}^{R})$ is the patch support weight of reflection point $\mathbf{q}_{it}^{R}$ in \eqref{eq:geometric_support}.  For $L$, $LD$, and $D$, coexisting reflected components are identified when the maximum candidate score $S_{it,m}^{R}$ is over the threshold $T_R$. Then the coexisting reflection indicator $c_{it}(k), k\in\{L, LD, D\}$ is set to 1; otherwise, it is set to 0. For $R$, $c_{it}(R)=0$, as reflection is already the dominant propagation mechanism. $c_{it}(k)$ will be next used in \eqref{eq:state_conditional_variances}.

\subsubsection{Diffraction}\par
Next, we infer the dominant propagation-state from continuous edge-related geometric information, retaining the uncertainty of finite patch boundaries. In this case, remember $\mathbf{q}_{itf}$ is  the intersection point.  Assume that $\mathbf{q}_{itf}$ is close to the edge and let $\mathbf{q}_{itf}^{E}$ be the closest point on the nearest edge segment of the patch boundary to $\mathbf{q}_{itf}$. The corresponding satellite-to-edge and receiver-to-edge distances are $d_{S,itf}=\|\mathbf{s}_{it}-\mathbf{q}_{itf}^{E}\|_2$ and $d_{R,itf}=\|\mathbf{r}_t-\mathbf{q}_{itf}^{E}\|_2$, respectively. The reconstructed patch boundary may be uncertain due to sparse 3D points. Also, diffraction can affect signals passing near a building edge. The first Fresnel-zone radius provides a length scale for this effect. We combine it with the boundary support scale $\ell_f$ to define
\begin{equation}\label{eq:edge_scale}
\ell^D_{itf}=\left(\ell_f^2+
\frac{\lambda_i d_{S,itf}d_{R,itf}}
{d_{S,itf}+d_{R,itf}}\right)^{1/2},
\end{equation}
where $\lambda_i$ is the signal wavelength, and $\ell_f$ is defined in \eqref{eq:boundary_scale}. The second term is the squared first Fresnel-zone radius. The two scales are combined using the root-sum-square form to account for both boundary uncertainty and diffraction effects. This allows the edge-proximity score to vary  smoothly near building edges.

Then, define the signed distance $\delta_{itf}$ from the intersection point $\mathbf{q}_{itf}$ to the polygonal boundary $\mathcal{H}_f$ as
\begin{equation}\label{eq:signed_edge_distance}
\delta_{itf}=\operatorname{sdist}\!\left(
\mathbf{U}_f^{\mathsf T}(\mathbf{q}_{itf}-\mathbf{c}_f),
\mathcal{H}_f\right),
\end{equation}
where $\operatorname{sdist}(\cdot)$ denotes the signed distance from a point to the polygonal boundary, $\delta_{itf}$ represents the distance to the patch boundary and indicates which side of the boundary the intersection point lies on. $\delta_{itf}$ is negative inside the patch and positive outside.

The LOS proximity to the edge is measured by the edge-proximity score $E_{itf}$
\begin{equation}\label{eq:edge_proximity}
E_{itf}=\exp\!\left(-\frac{\delta_{itf}^2}{2{\ell^D_{itf}}^2}\right).
\end{equation}
The Gaussian-kernel score is maximal at the boundary and decays smoothly and symmetrically with the distance on either side.

Motivated by the Keller cone condition~\cite{keller1962gtd}, the directional-consistency score $K_{itf}$ is defined as

\begin{equation}\label{eq:keller_score}
\begin{aligned}
K_{itf}
&=\exp\left(-\frac{\zeta_{itf}^2}
{2\sigma_{\mathrm{dir}}^2}\right),\\
\zeta_{itf}
&=\frac{|(\mathbf{s}_{it}-\mathbf{q}_{itf}^{E})^{\mathsf T}
\mathbf{h}_{itf}|}
{d_{S,itf}\|\mathbf{h}_{itf}\|_2}\\
&\quad-
\frac{|(\mathbf{r}_t-\mathbf{q}_{itf}^{E})^{\mathsf T}
\mathbf{h}_{itf}|}
{d_{R,itf}\|\mathbf{h}_{itf}\|_2}.
\end{aligned}
\end{equation}
where $\mathbf{h}_{itf}$ is the selected edge vector, and $\zeta_{itf}$ denotes the difference between the normalized edge-axis projections of the satellite and receiver directions, and $\sigma_{\mathrm{dir}}$ controls the tolerance for directional mismatch.
Combining edge proximity and directional consistency gives the diffraction-geometry support $D_{itf}$
\begin{equation}\label{eq:diffraction_candidate}
D_{itf}=E_{itf}K_{itf}.
\end{equation}

Since multiple diffraction paths may exist, the path with the highest diffraction support is selected as the dominant one. Let $\mathcal F_{it}^{E}$ denote the set of valid edge candidate patches. The dominant diffraction support $D_{it}$ is defined as 
\begin{equation}\label{eq:dominant_diffraction}
\begin{aligned}
f_{it}^{\star}
&=\arg\max_{f\in\mathcal F_{it}^{E}}D_{itf},\\
D_{it}
&=D_{itf_{it}^{\star}}.
\end{aligned}
\end{equation}

Remember that the signed boundary distance $\delta_{itf_{it}^{\star}}$ indicates whether the LOS intersection lies inside or outside the patch as \eqref{eq:signed_edge_distance}. Let $\delta_{itf_{it}^{\star}}$ denote the signed distance of the dominant patch $f_{it}^{\star}$.  Then, we define the soft outside score $o_{it}$ as
\begin{equation}\label{eq}
o_{it}=\operatorname{sigm}\left(
\frac{\delta_{itf_{it}^{\star}}}{\tau_{it}}\right),
\end{equation}
where $\tau_{it}$ controls the transition width, $\operatorname{sigm}(x)=\frac{1}{1+e^{-x}}$. $o_{it}$ measures how strongly the intersection is supported to lie outside the building patch. Larger values indicate positions outside the finite patch. Combining this outside-sensitive score $o_{it}$ with the diffraction support $D_{it}$ gives the four-propagation-state geometric evidence
\begin{equation}\label{eq:geometric_likelihood}
{\mathbf{b}}_{it}=
\begin{bmatrix}
o_{it}(1-D_{it})\\
o_{it}D_{it}\\
(1-o_{it})D_{it}\\
(1-o_{it})(1-D_{it})
\end{bmatrix},\quad
\end{equation}
$\mathbf b_{it}$ represents the geometry-based propagation-state probability estimates for the four propagation states $L$, $LD$, $D$, and $R$, respectively. These probabilities are then refined by the first-order Markov model to obtain $\boldsymbol{\alpha}_{it}$ with temporal information.

\subsubsection{First-Order Markov Propagation-state Estimation.}\par
The geometry-based propagation-state probability described above only characterizes the signal state at a single epoch, whereas the receiver's motion causes the propagation state to change over time. We therefore apply a first-order Markov model \cite{rabiner1989hmm} to obtain temporally consistent propagation-state probabilities. When two consecutive epochs refer to the same physical edge, the signed-distance change $ \Delta \delta_{itf}$ is
\begin{equation}\label{eq:edge_motion}
 \Delta \delta_{itf}=\delta_{itf_{it}^{\star}}
 - \delta_{i(t-1)f_{it}^{\star}}.
\end{equation}
The direction of motion relative to the occluded side is modeled as the motion direction score $\eta_{it}$
\begin{equation}\label{eq:motion_direction}
\eta_{it}=\operatorname{sigm}\!\left(
 -\frac{\Delta  \delta_{itf}}{\ell^D_{itf_{it}^{\star}}}\right).
\end{equation}
$\eta_{it}>0.5$ favors motion toward the inside of the patch, and $\eta_{it}<0.5$ favors motion toward the outside.

Let $\beta_{it}^{k}$ denote the motion-dependent self-transition parameter for propagation-state $k$, estimated from training data. Larger values favor persistence. Transitions are allocated between neighboring propagation states in the ordered sequence $[L,LD,D,R]$. 
Let $k_-$ and $k_+$ denote the preceding and following propagation states, respectively, and let $k'$ denote the destination state. The motion-dependent transition matrix is defined as
\begin{equation}\label{eq:transition_matrix}
\begin{aligned}
\Phi_{it}(k,k')
={}&\beta_{it}^{k}\mathbb{I}[k'=k]
+(1-\beta_{it}^{k})\\
&\hspace{-5.5em}\times
\begin{cases}
(1-\eta_{it})\mathbb{I}[k'=L]
+\eta_{it}\mathbb{I}[k'=LD],
& k=L,\\
(1-\eta_{it})\mathbb{I}[k'=k_-]
+\eta_{it}\mathbb{I}[k'=k_+],
& k\in\{LD,D\},\\
(1-\eta_{it})\mathbb{I}[k'=D]
+\eta_{it}\mathbb{I}[k'=R],
& k=R.
\end{cases}
\end{aligned}
\end{equation}
For example, when the current state is $L$, the next state can be either $L$ or $LD$. The probability of staying in $L$ is $\beta_{it}^{L}+(1-\beta_{it}^{L})(1-\eta_{it})$, while the probability of moving to $LD$ is $(1-\beta_{it}^{L})\eta_{it}$. A larger $\beta_{it}^{L}$ favors staying in $L$, while a larger $\eta_{it}$ favors moving to $LD$.

Combining the transition model with the current geometric evidence and the preceding propagation-state distribution yields the filtered propagation-state probability vector
\begin{equation}\label{eq:filtered_states}
\boldsymbol{\alpha}_{it}
=\operatorname{Norm}\!\left[
\mathbf{b}_{it}\odot
\boldsymbol{\Phi}_{it}^{\mathsf T}
\boldsymbol{\alpha}_{it-1}
\right],
\end{equation}
where $\boldsymbol{\Phi}_{it}$ denotes the transition matrix with entries $\Phi_{it}(k,k')$, $\odot$ denotes elementwise multiplication, $\boldsymbol{\alpha}_{it-1}$ denotes the propagation-state
probabilities at epoch $t-1$, and $\operatorname{Norm}(\cdot)$ denotes normalization to unit sum.  The resulting probabilities are used in \eqref{eq:single_difference_mixture}. They are computed from the nominal map geometry and are treated as fixed when evaluating the conditional single difference (SD) density. This filtered probability $\boldsymbol{\alpha}_{it}$ both reduces sudden state changes near uncertain building boundaries and allows the receiver to undergo state transitions as it crosses those boundaries smoothly.

\subsubsection{Propagation of Map Uncertainty.}\par
Map uncertainty can also affect the geometric prediction of reflected signals. Let $\mu_{it}^{R}(\mathbf u)$ denote the mean SD code error under reflection dominance. A map perturbation $\mathbf u$ may change this mean. We use the Jacobian $\mathbf J_{it}^{\mu}$ to describe this change:
\begin{equation}\label{eq:reflection_mean_jacobian}
\mathbf{J}_{it}^{\mu}=
\left.\nabla_{\mathbf{u}}\mu_{it}^{R}(\mathbf{u})
\right|_{\mathbf{u}=\mathbf{0}}.
\end{equation}
When $\mathbf u=\mathbf 0$, the mean is set to the nominal reflected-path excess $\Delta\rho_{it}^{R}$. For a small map perturbation, the mean is approximated as $\mu_{it}^{R}(\mathbf u)\approx\Delta\rho_{it}^{R}+(\mathbf J_{it}^{\mu})^{\mathsf T}\mathbf u$. This mean is used for the reflection state in \eqref{eq:state_mean_variance}. The map perturbation $\mathbf u$ is jointly estimated with the navigation states in \eqref{eq:optimal_state}.

\subsection{Propagation-Conditioned Correlated Heavy-Tailed GNSS/INS Estimation}\label{subsec:estimation}

\subsubsection{Propagation-Conditioned Student's-$t$ Error Model.}\par
Urban multipath and NLOS reception can produce non-Gaussian, heavy-tailed pseudorange errors. We model the rover-minus-base SD code error using a Student's-$t$ density parameterized by its conditional mean $\mu$ and actual variance $V$:
\begin{equation}\label{eq:student_t_density}
\begin{aligned}
\mathcal T_\nu(x;\mu,V)={}&
\frac{\Gamma((\nu+1)/2)}
{\Gamma(\nu/2)\sqrt{\pi(\nu-2)V}}\\
&\times\left(1+\frac{(x-\mu)^2}{(\nu-2)V}\right)^{-(\nu+1)/2},\quad \nu>2,
\end{aligned}
\end{equation}
where $\Gamma(\cdot)$ denotes the Gamma function and $\nu$ is the degrees of freedom. The squared scale parameter is $(\nu-2)V/\nu$.

Remember $\mathcal K=\{L,LD,D,R\}$ defined in~\ref{subsec:propagation}  denotes the four dominant propagation states, and let $\mathcal I_t$ contain the participating satellites at epoch $t$. A reflection candidate path is indexed by $a$, and $f(a)$ identifies its physical building patch.  Let $\mathcal F_{R,t}$ contain the distinct physical patches involved in these candidates and define $\mathbf m_t=\{m_f\}_{f\in\mathcal F_{R,t}}$, where $m_f\in\{G,M\}$ denotes glass or masonry, respectively. The map perturbation $\mathbf u$ is shared by the observation model. 

For propagation-state $k\in\mathcal K$, the conditional mean and actual variance are denoted by $(\mu_{it,\mathbf m_t}^{k}(\mathbf u),V_{it,\mathbf m_t}^{k})$. 
Since the ranging error can be determined by the geometric information of the propagation path for multipath and diffraction, we assume zero mean and larger variances for propagation states $L$, $LD$, and $D$. And for  propagation-state $R$, we use the reflected-path mean derived  at the end of~\ref{subsec:propagation}. The conditional means are
\begin{equation}\label{eq:state_mean_variance}
\mu_{it,\mathbf m_t}^{k}(\mathbf u)=
\begin{cases}
0, &k\in\{L,LD,D\},\\
\Delta\rho_{it}^{R}+(\mathbf J_{it}^{\mu})^{\mathsf T}\mathbf u,
&k=R.
\end{cases}
\end{equation}

The conditional variance includes tracking noise and propagation-state uncertainty. The vegetation power fraction $T_{it}^{\mathrm{veg}}$ and the material-dependent reflection power fraction $\mathcal R_{it,m}$ are defined in \eqref{eq:vegetation_power} and \eqref{eq:reflection_power}, respectively. The effective power fraction $T_{it,\mathbf m_t}^{k}$ for each propagation state is given by
\begin{equation}\label{eq:effective_power_fraction}
T_{it,\mathbf m_t}^{k}=
\begin{cases}
T_{it}^{\mathrm{veg}}, &k\in\{L,LD,D\},\\
\mathcal R_{it,m_{f(a)}}T_{it}^{\mathrm{veg}}, &k=R.
\end{cases}
\end{equation}
The SD tracking variance is therefore
\begin{equation}\label{eq:single_difference_base_variance}
V_{it,\mathbf m_t}^{\mathrm{SD},k}
=
\frac{V_{it}^{\mathrm{rov}}}
{T_{it,\mathbf m_t}^{k}}
+V_{it}^{\mathrm{base}},
\end{equation}
where $V_{it}^{\mathrm{rov}}$ and $V_{it}^{\mathrm{base}}$ are the rover and base code-error variances. 

Accordingly, the conditional component variances are
\begin{equation}\label{eq:state_conditional_variances}
\begin{aligned}
V_{it,\mathbf m_t}^{L}={}&V_{it,\mathbf m_t}^{\mathrm{SD},L}
+c_{it}(L)Q_{it,\mathbf m_t}^{\mathrm{co}},\\
V_{it,\mathbf m_t}^{LD}={}&V_{it,\mathbf m_t}^{\mathrm{SD},LD}
+(\sigma_{it}^{B})^2
+c_{it}(LD)Q_{it,\mathbf m_t}^{\mathrm{co}},\\
V_{it,\mathbf m_t}^{D}={}&V_{it,\mathbf m_t}^{\mathrm{SD},D}
+(\sigma_{it}^{B})^2+(\sigma_{it}^{D})^2\\
&+c_{it}(D)Q_{it,\mathbf m_t}^{\mathrm{co}},\\
V_{it,\mathbf m_t}^{R}={}&V_{it,\mathbf m_t}^{\mathrm{SD},R}.
\end{aligned}
\end{equation}
where, $c_{it}(k)$ is the geometry-based coexistence indicator defined in~\ref{subsec:propagation}, $Q_{it,\mathbf m_t}^{\mathrm{co}}$ is the additional code-error variance attributed to coexisting reflections that is obtained from training data. And  $\sigma_{it}^{B}$ and $\sigma_{it}^{D}$ denote the boundary- and diffraction-related uncertainty scales, respectively. They are empirically calibrated based on the reconstructed boundary scale $\ell_f$ in \eqref{eq:boundary_scale} and the Fresnel-aware diffraction support $D_{it}$ in \eqref{eq:dominant_diffraction}, respectively. These conditional means and variances define the Student's-$t$ error distributions for different propagation states.

\subsubsection{Propagation-Conditioned SD Mixture Density.}\par

Since the propagation state is uncertain, we combine the Student's-$t$ error distributions using their corresponding state probabilities. To derive the propagation-conditioned SD mixture density, we apply the law of total probability to marginalize over the latent propagation states.  The conditional probability product rule then expresses each term as the product of its propagation-state weight  and Student's-$t$ error density. Applying these two laws to the propagation-state  gives the SD mixture density $p_{it}^{\mathrm{SD}}(x\mid\mathbf m_t,\mathbf u)$

\begin{equation}\label{eq:single_difference_mixture}
\begin{aligned}[b]
&p_{it}^{\mathrm{SD}}(x\mid\mathbf m_t,\mathbf u)
=\sum_{k\in\mathcal K}
p_{it}(k\mid\mathbf m_t,\mathbf u)
p_{it}(x\mid k,\mathbf m_t,\mathbf u)\\
&=\sum_{k\in\mathcal K}\alpha_{it}^{k}
\mathcal T_\nu\!\left(
x;\mu_{it,\mathbf m_t}^{k}(\mathbf u),
V_{it,\mathbf m_t}^{k}\right).
\end{aligned}
\end{equation}
where $\alpha_{it}^{k}$ denotes the propagation-state probabilities of propagation-state $k$ from \eqref{eq:filtered_states}. All four propagation-state supports are included in each satellite SD density. 
It is in this equation that scattering material and complete propagation-state modeling finally converge into an integral part of a generic GNSS multipath pipeline.

\subsubsection{Correlated Double-Difference Observation Density.}\par
For satellite $i$ at epoch $t$, let $x_{it}=\varepsilon_{it}^{\mathrm{rov}}-\varepsilon_{it}^{\mathrm{base}}$ denote its rover-base SD error. Within reference group $g$, let $s_g$ denote the reference satellite and $\mathcal S_{g,t}$ the set of non-reference satellites. The DD error is $e_{it}=x_{it}-x_{s_g,t}.$
Under the conditional independence model with finite SD error variances, DD errors sharing a reference satellite have a covariance equal to the reference SD error variance. Since the difference of independent Student's-$t$ variables does not generally follow a Student's-$t$ distribution, we construct their full joint density to preserve this dependence.

Given $\mathbf m_t$ and $\mathbf u$, the SD errors of the reference and non-reference satellites are assumed conditionally independent. Applying the conditional independence factorization gives the joint SD density $p(\mathbf x_{g,t}\mid\mathbf m_t,\mathbf u)$
\begin{equation}\label{eq:joint_sd_density}
\begin{aligned}
p(\mathbf x_{g,t}\mid\mathbf m_t,\mathbf u)
&=p_{s_g,t}^{\mathrm{SD}}(x_{s_g,t}\mid\mathbf m_t,\mathbf u)\\
&\quad\times\prod_{i\in\mathcal S_{g,t}}
 p_{it}^{\mathrm{SD}}(x_{it}\mid\mathbf m_t,\mathbf u),
\end{aligned}
\end{equation}
where $\mathbf x_{g,t}=[x_{s_g,t},x_{i_1t},\ldots,x_{i_{|\mathcal S_{g,t}|}t}]^{\mathsf T}$ collects the reference and non-reference SD errors.

We transform $\mathbf x_{g,t}$ into $(\mathbf e_{g,t},x_{s_g,t})$, where $\mathbf e_{g,t}=[e_{i_1t},\ldots,e_{i_{|\mathcal S_{g,t}|}t}]^{\mathsf T}$ denotes the DD error vector of reference group $g$ at epoch $t$. Since $x_{it}=e_{it}+x_{s_g,t}$,  the transformation has a unit Jacobian determinant. Applying this transformation and the conditional independence factorization gives
\begin{equation}\label{eq:transformed_joint_density}
\begin{aligned}
&p(\mathbf e_{g,t},x_{s_g,t}\mid\mathbf m_t,\mathbf u)
=p(\mathbf x_{g,t}\mid\mathbf m_t,\mathbf u)\\
&=p_{s_g,t}^{\mathrm{SD}}(x_{s_g,t}\mid\mathbf m_t,\mathbf u)\times\prod_{i\in\mathcal S_{g,t}}
 p_{it}^{\mathrm{SD}}(e_{it}+x_{s_g,t}\mid\mathbf m_t,\mathbf u).
\end{aligned}
\end{equation}
where $p_{s_g,t}^{\mathrm{SD}}(x_{s_g,t}\mid\mathbf m_t,\mathbf u)$ is the reference-satellite SD density, $p_{it}^{\mathrm{SD}}(e_{it}+x_{s_g,t}\mid\mathbf m_t,\mathbf u)$ is the non-reference satellite SD density.
The reference-satellite SD error cannot be determined from the DD residuals alone. Therefore, the continuous marginalization rule is applied to integrate over all its possible values, yielding 
\begin{equation}\label{eq:reference_integral}
\begin{aligned}
&p(\mathbf e_{g,t}\mid\mathbf m_t,\mathbf u)=\int_{-\infty}^{\infty}p(\mathbf e_{g,t},x_{s_g,t}\mid\mathbf m_t,\mathbf u) \,dx_{s_g,t} .
\end{aligned}
\end{equation}
where, $p(\mathbf e_{g,t}\mid\mathbf m_t,\mathbf u)$  denotes the conditional probability density of the DD residuals in reference group $g$, given the material assignments $\mathbf m_t$ and map perturbation $\mathbf u$.

According to the conditional independence factorization for random vectors, groups that are independent under the same conditioning information have a product joint density. Assuming conditional independence across reference groups given the shared material assignment and map perturbation, their joint density factorizes as $p(\mathbf e_t\mid\mathbf m_t,\mathbf u)$
\begin{equation}\label{eq:joint_dd_density}
p(\mathbf e_t\mid\mathbf m_t,\mathbf u)
=\prod_{g\in\mathcal G_t}
 p(\mathbf e_{g,t}\mid\mathbf m_t,\mathbf u),
\end{equation}
where $\mathcal G_t$ is the set of DD reference groups and $\mathbf e_t$ concatenates their DD residual vectors. 

\subsubsection{Sliding-Window Shared-Material Marginalization.}\par
A physical reflecting patch can contribute to observations from different satellites, DD reference groups, and epochs. Its material assignment is therefore shared wherever the same physical patch is observed. Let $\mathcal W=\{t_1,t_2,\ldots,t_{|\mathcal W|}\}$ denote the epoch set within the sliding window; $|\mathcal W|$ is the number of included epochs. Define the set of distinct candidate reflecting patches in the window as $\mathcal F_{R,\mathcal W}=\bigcup_{t\in\mathcal W}\mathcal F_{R,t}$.
Let $\mathbf m_{\mathcal W}=\{m_f\}_{f\in\mathcal F_{R,\mathcal W}}$ denote the window-wide material assignment. The window DD residual collection is $\mathbf e_{\mathcal W}=\{\mathbf e_t\}_{t\in\mathcal W}$.

To account for material uncertainty, we consider all possible material assignments across the sliding window. The law of total probability and the conditional probability product rule are applied to marginalize the shared material. Assuming independent material priors and conditionally independent observation errors across epochs and reference groups, the joint DD density $p(\mathbf e_{\mathcal W}\mid\mathbf u)$ is given by
\begin{equation}\label{eq:window_dd_density}
\begin{aligned}
&p(\mathbf e_{\mathcal W}\mid\mathbf u)=\sum_{\mathbf m_{\mathcal W}}
p(\mathbf e_{\mathcal W},\mathbf m_{\mathcal W}\mid\mathbf u)\\
&=\sum_{\mathbf m_{\mathcal W}}
p(\mathbf m_{\mathcal W}\mid\mathbf u)
p(\mathbf e_{\mathcal W}\mid\mathbf m_{\mathcal W},\mathbf u)\\
&=\sum_{\mathbf m_{\mathcal W}}
\left[\prod_{f\in\mathcal F_{R,\mathcal W}}
P_f(m_f)\right]\times\prod_{t\in\mathcal W}
p(\mathbf e_t\mid\mathbf m_t,\mathbf u).
\end{aligned}
\end{equation}
where, $\mathcal F_{R,\mathcal W}$ denotes the set of distinct reflecting patches within the window, and $\mathbf m_{\mathcal W}$ contains their shared material assignments. The summation in \eqref{eq:window_dd_density} covers all configurations $m_f\in\{G,M\}$, while $\mathbf m_t$ denotes the corresponding material assignments relevant to epoch $t$. The normalized patch-material supports $P_f(m_f)$ from \eqref{eq:patch_material} are used as factorized mixture weights. Each physical patch contributes its material support only once over the entire window.

\subsubsection{Sliding-Window Factor-Graph Optimization.}\par

The resulting window-level correlated DD likelihood
is incorporated into a sliding-window GNSS/INS
factor graph. Let $\boldsymbol\psi$ collect the
navigation states, including position, velocity,
attitude, IMU biases, and GNSS states.
The shared map perturbation $\mathbf u$ follows
a Gaussian prior
$\mathbf u\sim\mathcal N(\mathbf 0,\boldsymbol\Sigma_u)$.
The joint optimization is formulated as
\begin{equation}\label{eq:optimal_state}
\begin{aligned}
&(\hat{\boldsymbol\psi},\hat{\mathbf u})=\arg\min_{\boldsymbol\psi,\mathbf u}
\Bigl[
\mathcal J_{\mathrm{IMU}}(\boldsymbol\psi)+\mathcal J_{\mathrm{CP}}(\boldsymbol\psi)
+\mathcal J_{\mathrm{Dop}}(\boldsymbol\psi)\\
&\quad-2\log p\!\left(
\mathbf e_{\mathcal W}(\boldsymbol\psi)
\mid\mathbf u\right)+\mathbf u^{\mathsf T}
\boldsymbol\Sigma_u^{-1}\mathbf u+\bigl\|
\mathbf r^{\mathrm{pri}}(\boldsymbol\psi,\mathbf u)
\bigr\|_{\boldsymbol\Lambda_{\mathrm{pri}}}^{2}
\Bigr].
\end{aligned}
\end{equation}
where $\mathcal J_{\mathrm{IMU}}$,
$\mathcal J_{\mathrm{CP}}$, and
$\mathcal J_{\mathrm{Dop}}$ denote the IMU,
carrier-phase, and Doppler factor costs,
respectively.
The term
$p(\mathbf e_{\mathcal W}(\boldsymbol\psi)
\mid\mathbf u)$ represents the window-level
DD likelihood with shared material uncertainty.
The matrix $\boldsymbol\Sigma_u$ denotes
the prior covariance of the map perturbation.
The residual $\mathbf r^{\mathrm{pri}}$
and information matrix
$\boldsymbol\Lambda_{\mathrm{pri}}$
define the sliding-window marginalization prior.

The joint estimation of $\mathbf u$ and $\boldsymbol\psi$ enables consistent map alignment using observations across multiple satellites and epochs. By incorporating the reflection sensitivity $\mathbf J_{it}^{\mu}$, the proposed framework directly links shared map-alignment uncertainty to the correction of reflection-induced ranging errors, improving the physical consistency and robustness of urban GNSS positioning.

\section{Experimental Results and Discussion}\label{Experimental}
\label{sec:experiments}

\subsection{Experimental Setup}
\label{subsec:exp_setup}

\begin{figure}[pos=htbp]
    \centering

    \subfloat[]{
        \includegraphics[width=0.95\columnwidth]
        {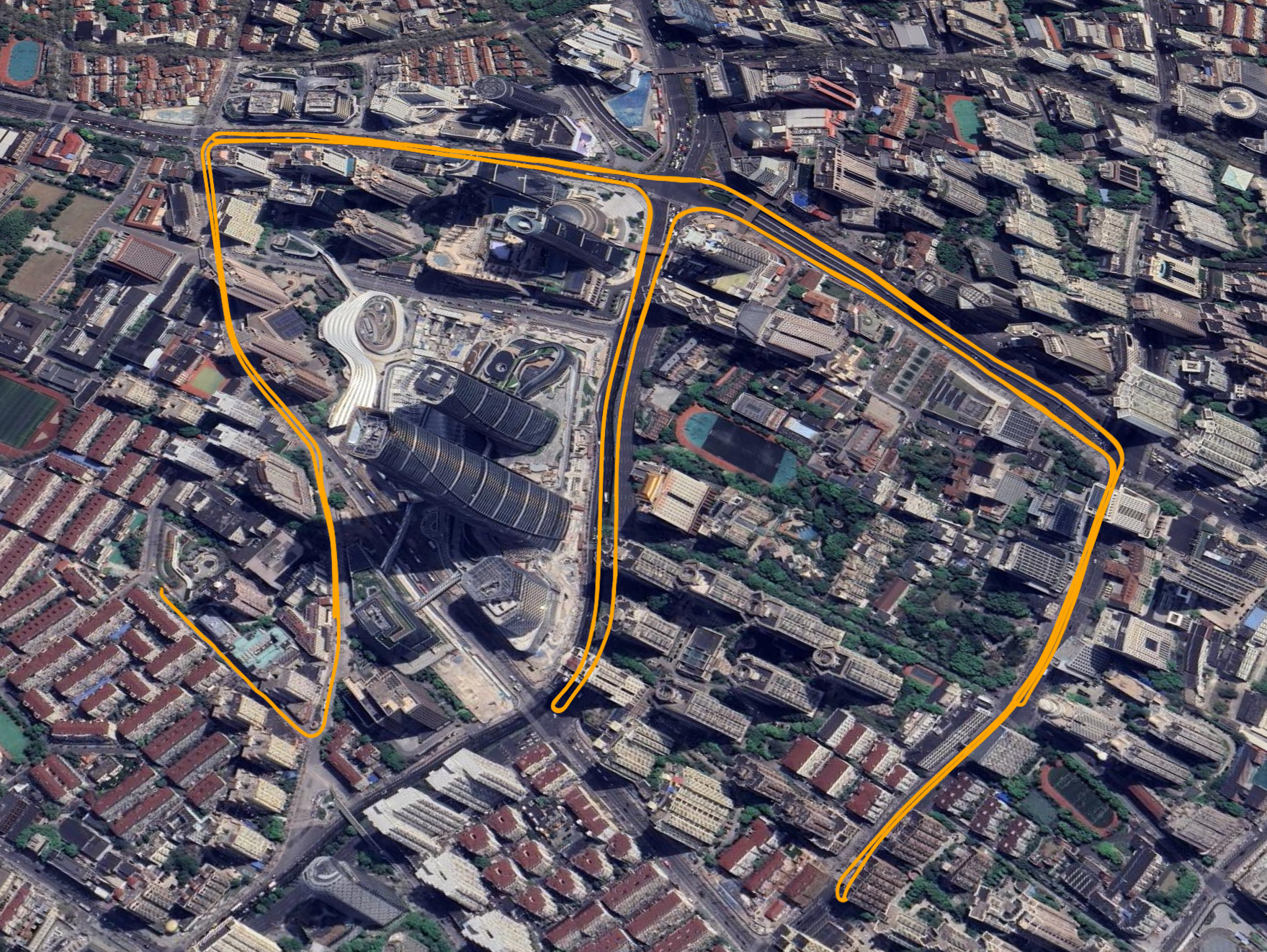}
        \label{fig:scene_a}
    }

    \subfloat[]{
        \includegraphics[width=0.95\columnwidth]
        {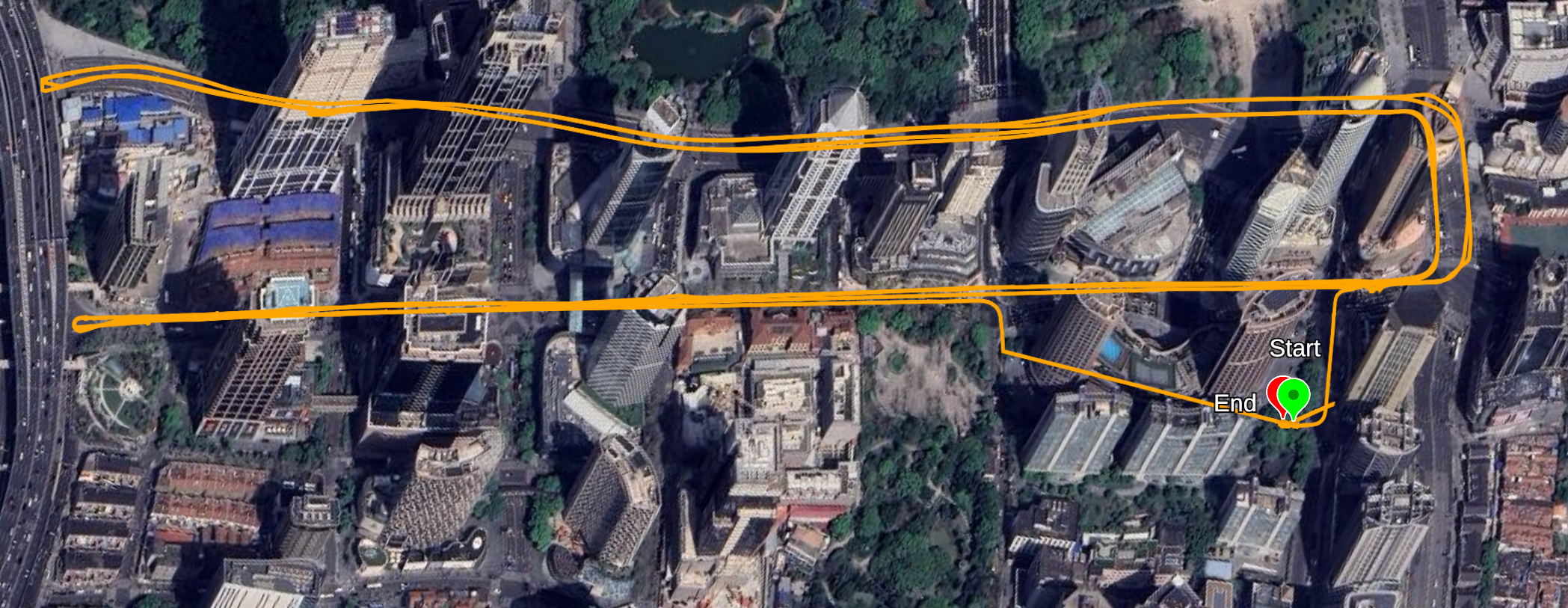}
        \label{fig:scene_b}
    }

    \subfloat[]{
        \includegraphics[width=0.95\columnwidth]
        {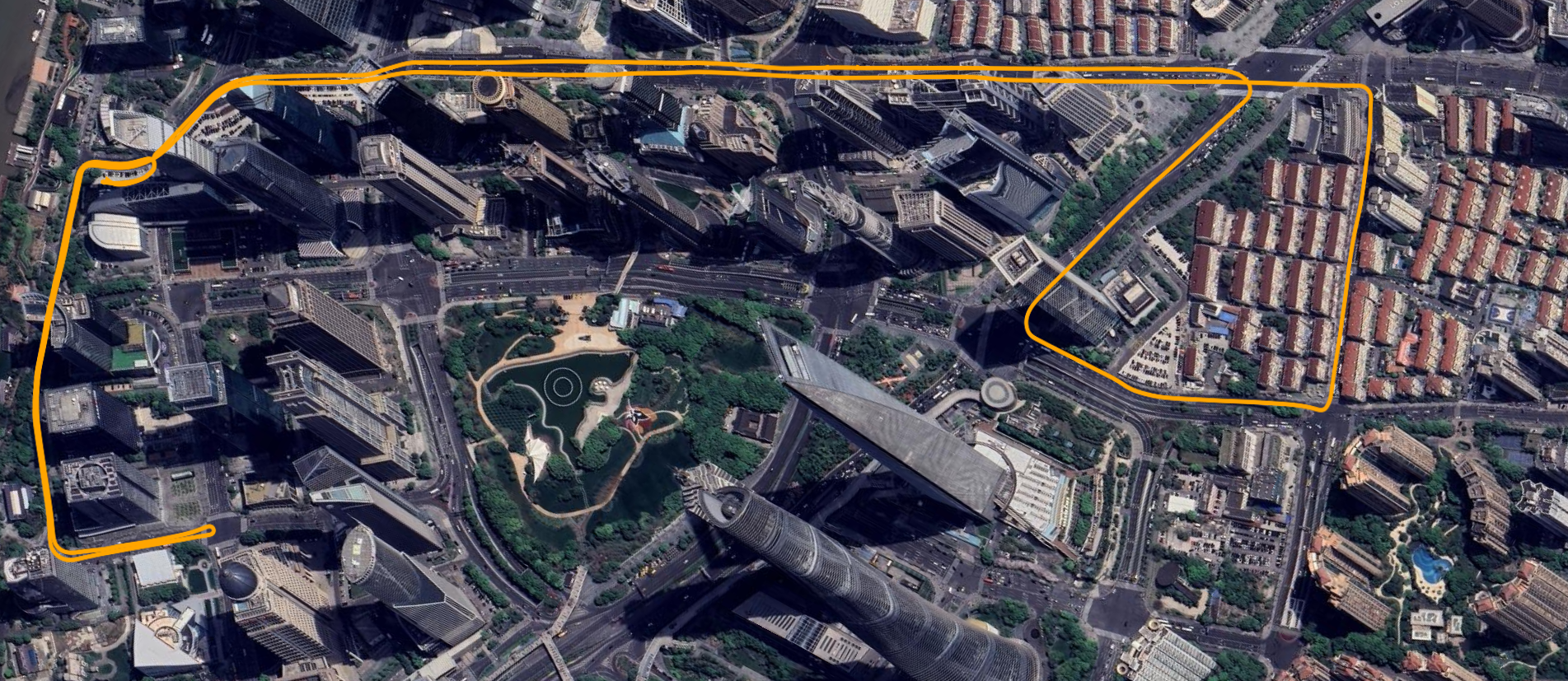}
        \label{fig:scene_c}
    }

    \caption{Overview of the three experimental scenes:
    (a) Scene 1; (b) Scene 2; (c) Scene 3.}
    \label{fig:experimental_scenes}
\end{figure}

Three field datasets were collected in Shanghai, China, on August 6, 2026. All three test areas contain tall buildings with glass curtain walls. Roadside trees were also dense during the data collection campaign. These features provide representative conditions for evaluating building reflections, diffraction, and vegetation effects in urban GNSS positioning. Fig.~\ref{fig:experimental_scenes} shows the three test areas, with the driving routes highlighted in yellow. The UrbanV2X Small Loop dataset \cite{qin2025urbanv2x} was included as an additional evaluation set. The four datasets are denoted as Urban Dataset 1, Urban Dataset 2, Urban Dataset 3, and UrbanV2X in the following experiments.

\begin{figure}[pos=htbp]
  \centering
  \includegraphics[width=0.96\linewidth]{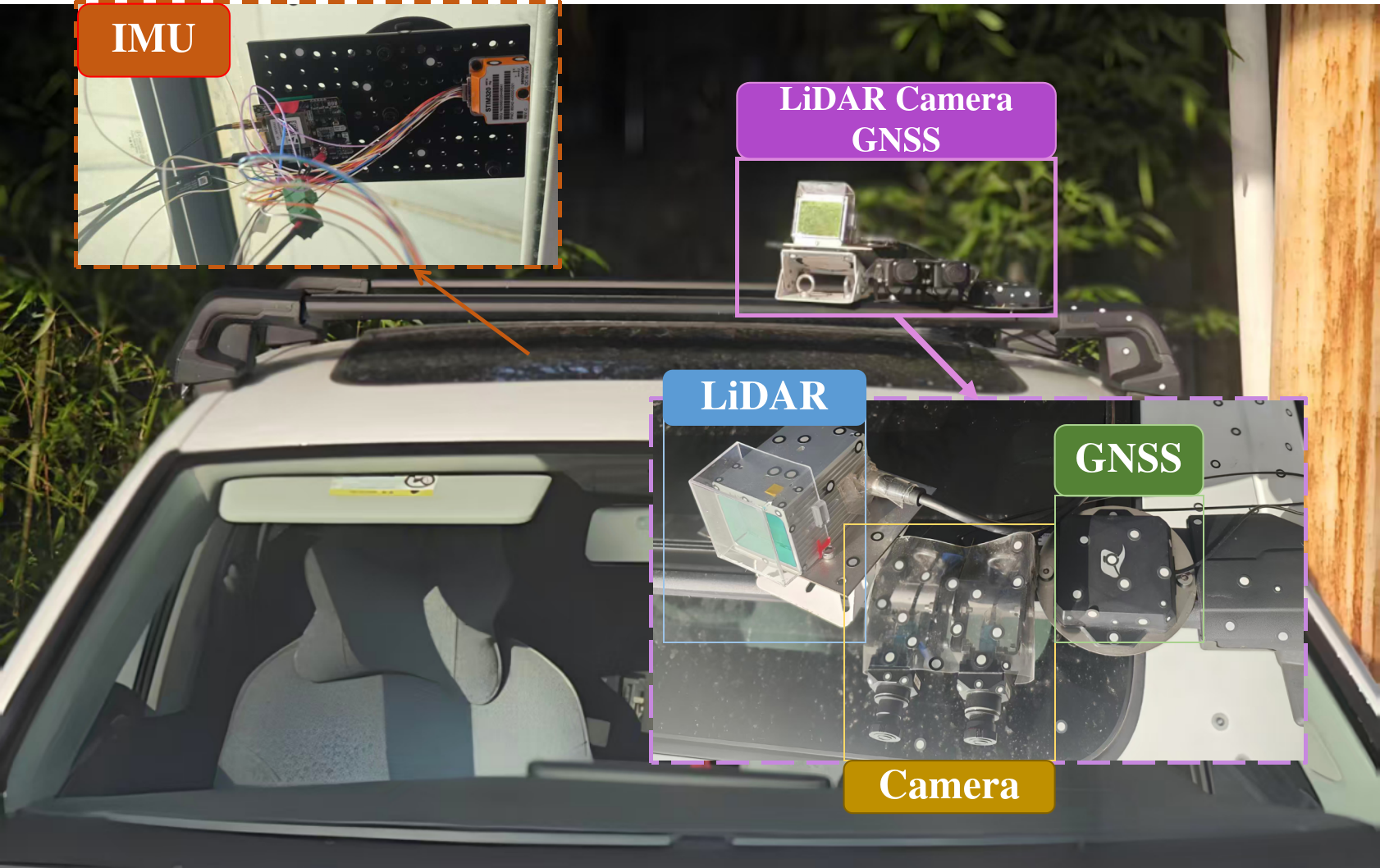}
  \caption{Experimental platform and onboard sensing equipment.}
  \label{fig:experimental_platform}
\end{figure}

For the three Shanghai field datasets, a multi-sensor experimental platform was developed, integrating GNSS, inertial sensors, LiDAR, and camera systems. The equipment configuration is summarized in Table~\ref{tab:experimental_equipment}, and the sensor installation locations are shown in Fig.~\ref{fig:experimental_platform}. GNSS measurements were integrated with a tactical-grade IMU using NovAtel Inertial Explorer 8.9 to generate the reference trajectory. A lower-precision IMU was used for position estimation. LiDAR measurements were combined with the reference trajectory to generate a reference 3D map, while camera images were used for visual reconstruction and semantic material analysis. The platform ensured reliable data collection under rainy weather conditions. An onboard computing platform was used during field data collection, while subsequent processing was performed offline on a workstation.
 
\begin{table}[pos=htbp]
\caption{Configuration of the experimental platform.}
\label{tab:experimental_equipment}
\centering
\setlength{\tabcolsep}{3pt}
\begin{tabular}{p{0.22\columnwidth} p{0.25\columnwidth} p{0.43\columnwidth}}
\hline
\textbf{Component} & \textbf{Model} & \textbf{Specifications} \\
\hline

GNSS Receiver 
& Septentrio mosaic-X5 
& Multi-frequency and multi-constellation RTK receiver \\

GNSS Antenna 
& Quectel YEGD006U1A 
& Full-band GNSS antenna \\

Reference IMU 
& STIM320 
& Tactical-grade IMU for inertial navigation \\

LiDAR 
& Livox Avia 
& FOV: $70.4^\circ$ (H), $77.2^\circ$ (V) \\

LiDAR IMU 
& Bosch BMI088 
& Built-in IMU of Livox Avia \\

Camera 
& ALG-TECH GMSL OX08B 
& FOV: $120^\circ$ \\

Onboard Computer 
& Jetson AGX Orin 
& Developer Kit with 64 GB memory \\

Processing PC 
& Intel Core Ultra 9 285K +
RTX 5090D 
& 24-core CPU, 48 GB DDR5-8000 memory, 
32 GB GPU memory \\

\hline
\end{tabular}
\end{table}

\subsection{ Results and Discussion}
\label{subsec:exp_results}

\subsubsection{Material Segmentation}
\label{subsubsec:material_segmentation}

\begin{figure*}[pos=tp]
    \centering

    \begin{minipage}[t]{0.47\textwidth}
        \centering
        \includegraphics[
            width=\linewidth,
            height=0.27\textheight,
            keepaspectratio
        ]{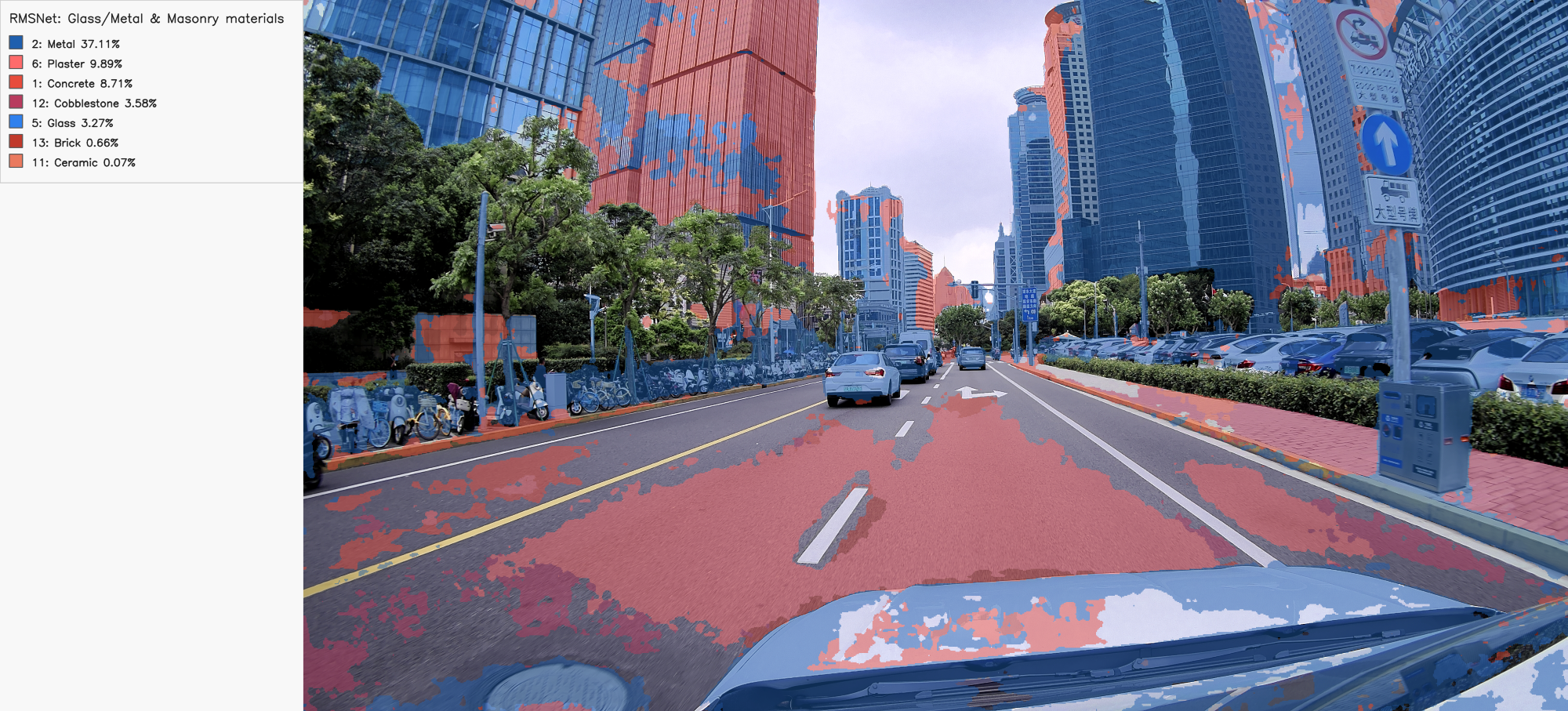}
        \par{\small (a) RMSNet}
    \end{minipage}
    \hfill
    \begin{minipage}[t]{0.47\textwidth}
        \centering
        \includegraphics[
            width=\linewidth,
            height=0.27\textheight,
            keepaspectratio
        ]{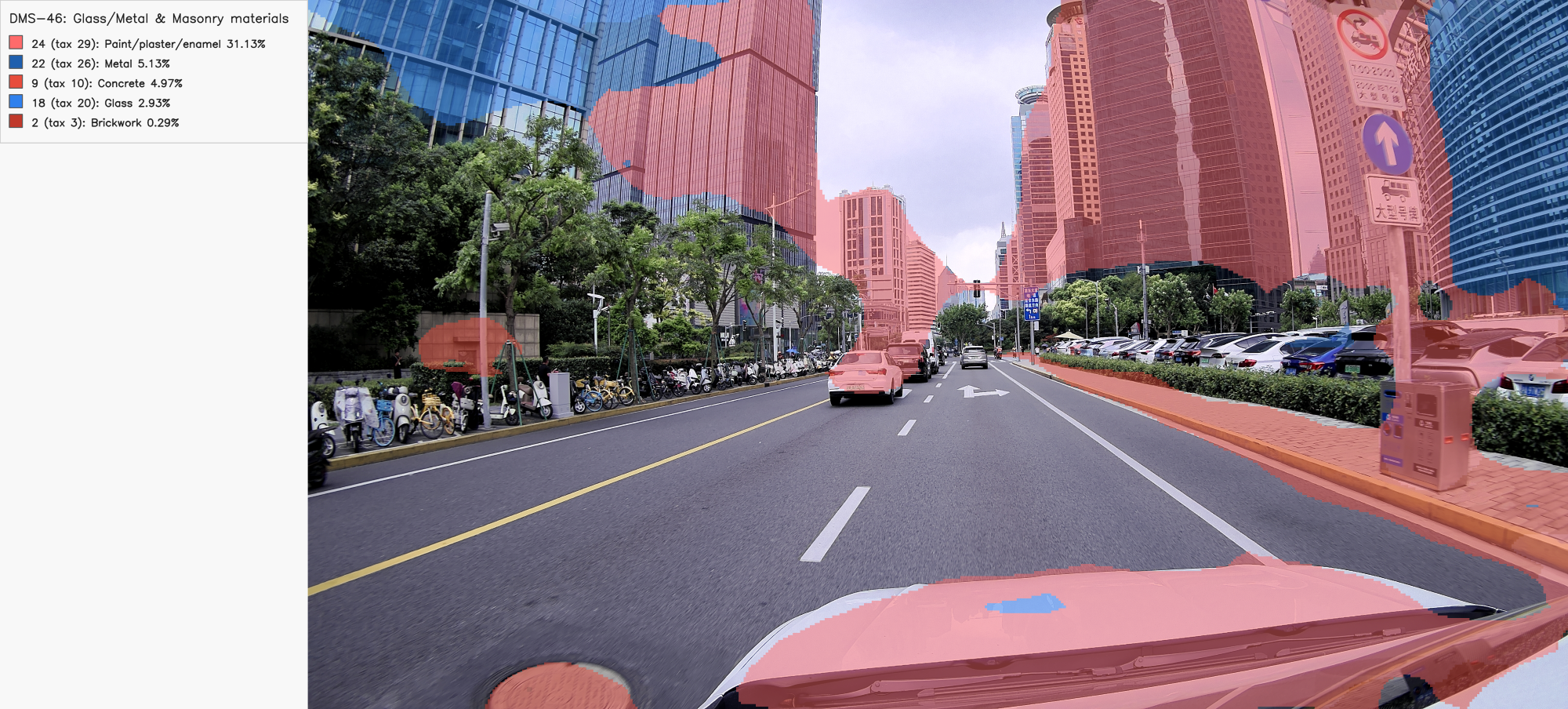}
        \par{\small (b) ML-DMS}
    \end{minipage}

    \vspace{1mm}

    \begin{minipage}[t]{0.47\textwidth}
        \centering
        \includegraphics[
            width=\linewidth,
            height=0.27\textheight,
            keepaspectratio
        ]{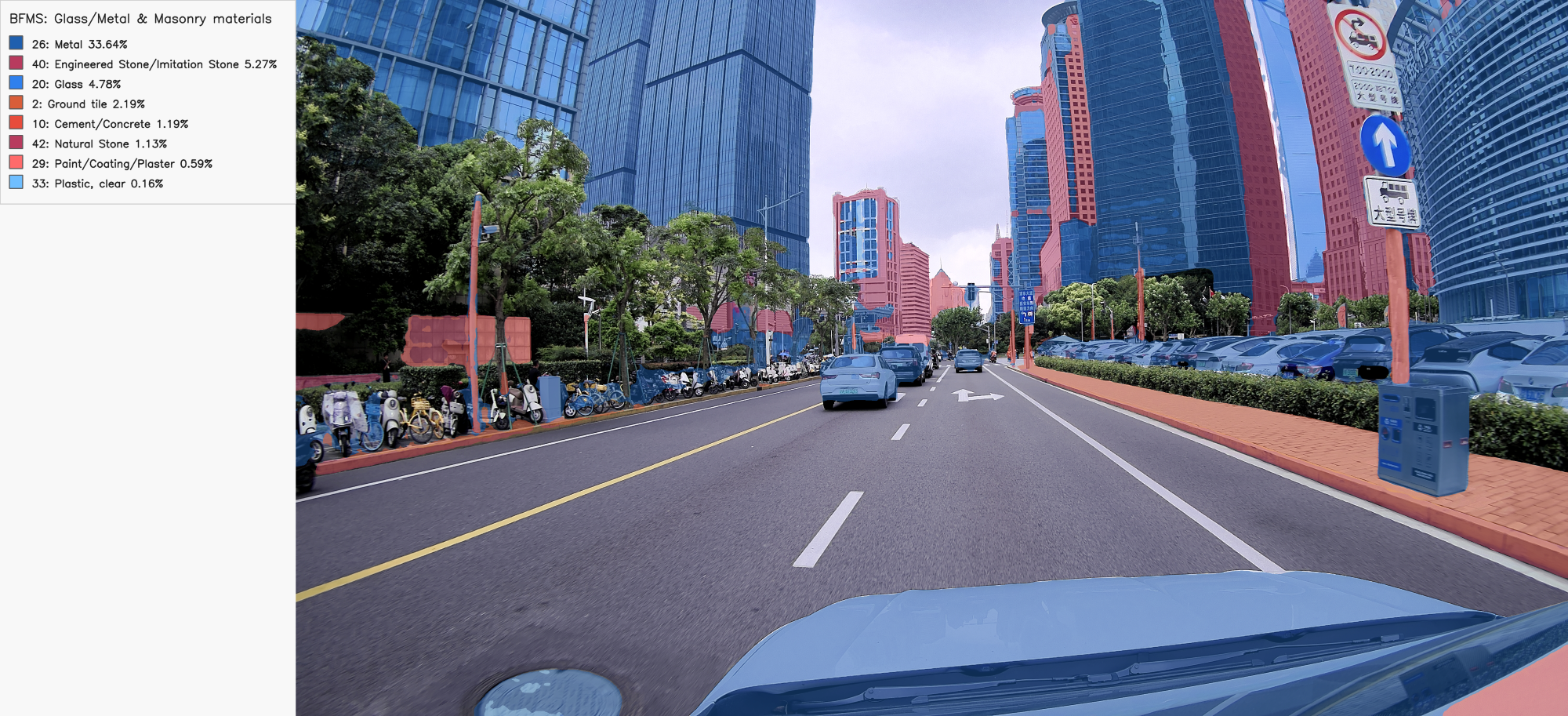}
        \par{\small (c) BFMS}
    \end{minipage}
    \hfill
    \begin{minipage}[t]{0.47\textwidth}
        \centering
        \includegraphics[
            width=\linewidth,
            height=0.27\textheight,
            keepaspectratio
        ]{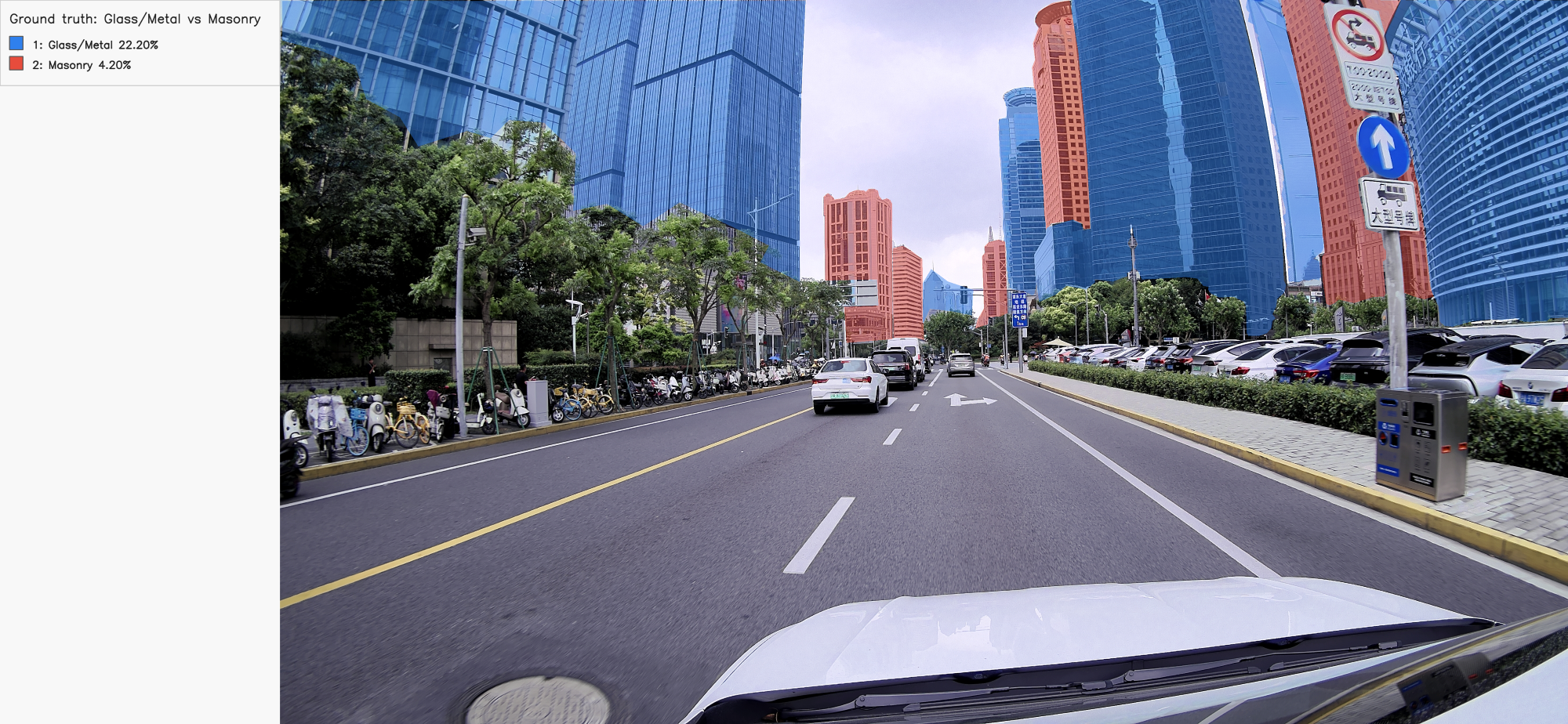}
        \par{\small (d) Proposed method}
    \end{minipage}

    \caption{Qualitative material-segmentation comparison
    on the same field-test images:
    (a) RMSNet, (b) ML-DMS, (c) BFMS,
    and (d) Proposed method.}
    \label{fig:segmentation_comparison}
\end{figure*}

\begin{table*}[t]
\centering
\caption{Material segmentation results on the three field datasets (\%). Higher values indicate better performance. }
\label{tab:material_segmentation}
\setlength{\tabcolsep}{5pt}
\renewcommand{\arraystretch}{1.12}
\begin{tabular}{llccccc}
\hline
Set & Method & Glass IoU$\uparrow$ & Masonry IoU$\uparrow$ & mIoU$_2$$\uparrow$ & Glass Precision$\uparrow$ & Masonry Precision$\uparrow$ \\
\hline
\multirow{4}{*}{Urban Dataset 1}
  & BFMS     & 23.87 & 11.89 & 17.88 & 27.56 & 28.55 \\
  & ML-DMS   & 18.79 &  6.10 & 12.45 & 34.37 & 11.31 \\
  & RMSNet   & 26.57 & 28.23 & 27.40 & 28.16 & 40.04 \\
  & Proposed & \textbf{55.18} & \textbf{53.98} & \textbf{54.58} & \textbf{74.78} & \textbf{68.92} \\
\hline
\multirow{4}{*}{Urban Dataset 2}
  & BFMS     & 17.45 & 11.72 & 14.58 & 21.13 & 29.12 \\
  & ML-DMS   & 17.28 &  1.55 &  9.41 & 37.23 &  3.15 \\
  & RMSNet   & 26.39 & 20.25 & 23.32 & 27.62 & 28.28 \\
  & Proposed & \textbf{57.26} & \textbf{52.74} & \textbf{55.00} & \textbf{82.64} & \textbf{60.35} \\
\hline
\multirow{4}{*}{Urban Dataset 3}
  & BFMS     & 33.69 & 18.45 & 26.07 & 34.91 & 37.11 \\
  & ML-DMS   & 22.07 &  0.34 & 11.21 & 49.71 &  1.07 \\
  & RMSNet   & 26.73 &  7.10 & 16.91 & 28.68 & 10.04 \\
  & Proposed & \textbf{84.67} & \textbf{73.01} & \textbf{78.84} & \textbf{91.55} & \textbf{83.98} \\
\hline
\end{tabular}
\end{table*}

\begin{figure*}[pos=tp]
    \centering

    \begin{minipage}[t]{0.31\textwidth}
        \centering
        \includegraphics[
            width=\linewidth,
            height=0.23\textheight,
            keepaspectratio
        ]{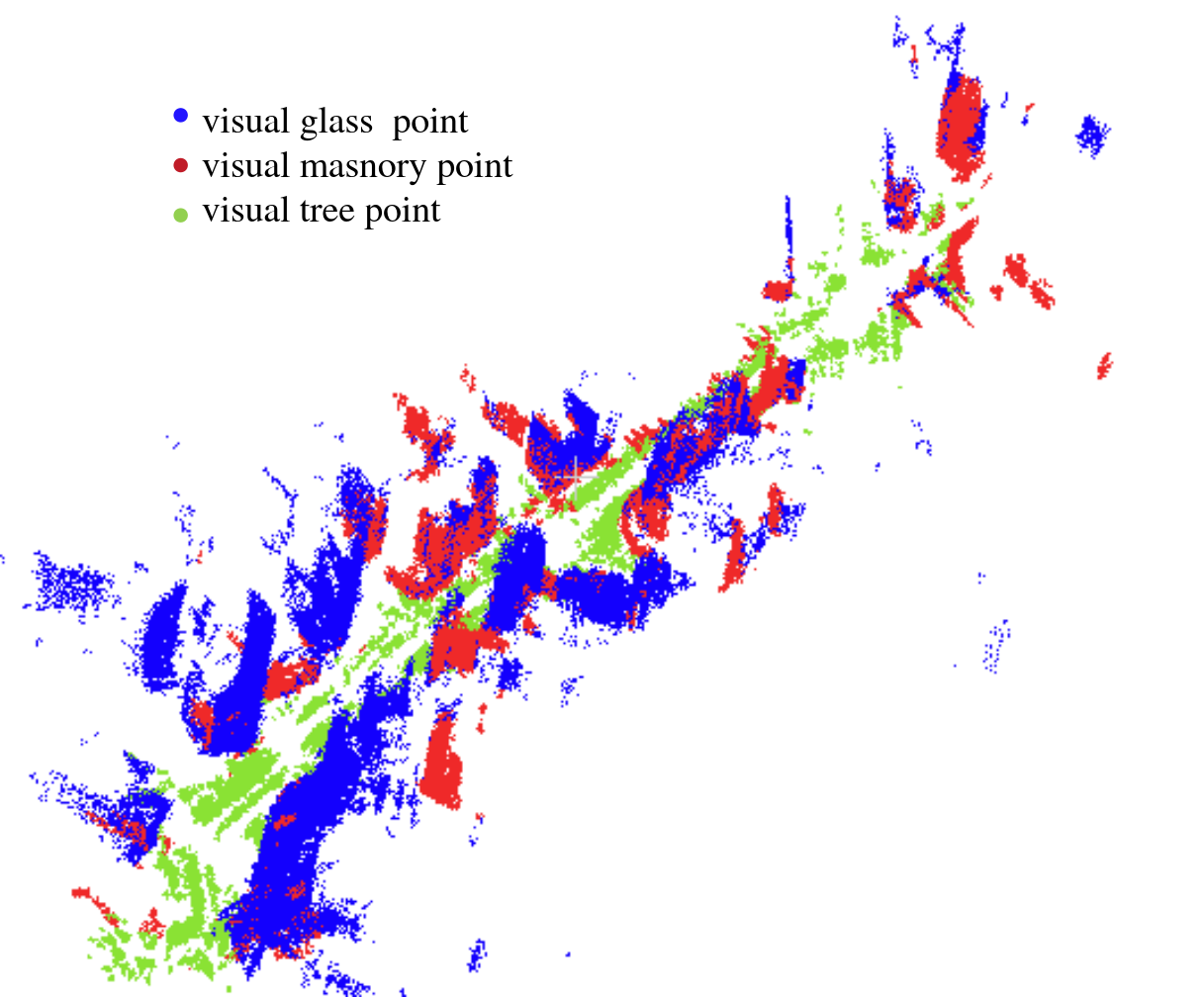}
        \par{\small (a) Material-labeled point cloud}
    \end{minipage}
    \hfill
    \begin{minipage}[t]{0.31\textwidth}
        \centering
        \includegraphics[
            width=\linewidth,
            height=0.23\textheight,
            keepaspectratio
        ]{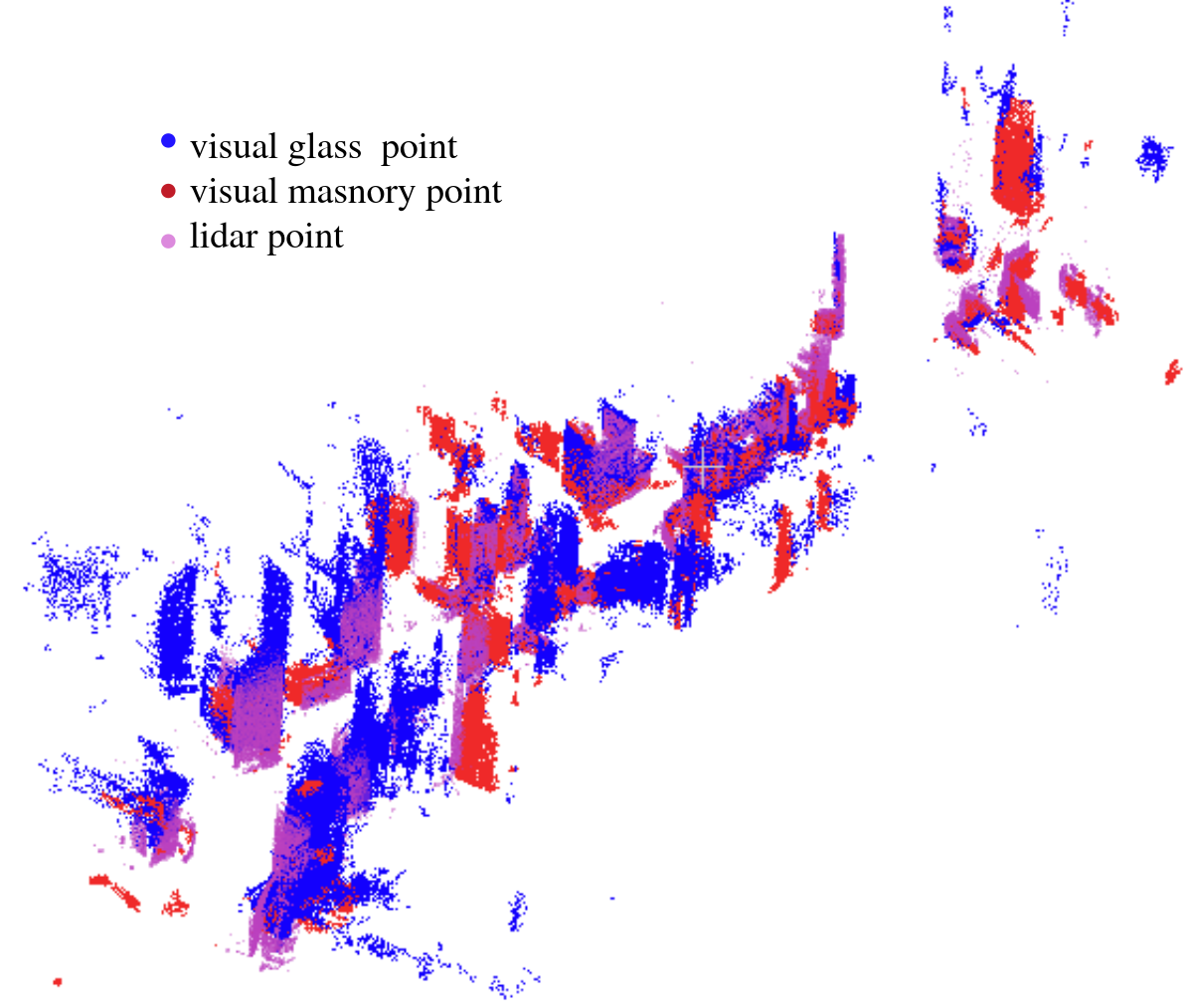}
        \par{\small (b) Comparison with LiDAR point cloud}
    \end{minipage}
    \hfill
    \begin{minipage}[t]{0.31\textwidth}
        \centering
        \includegraphics[
            width=\linewidth,
            height=0.23\textheight,
            keepaspectratio
        ]{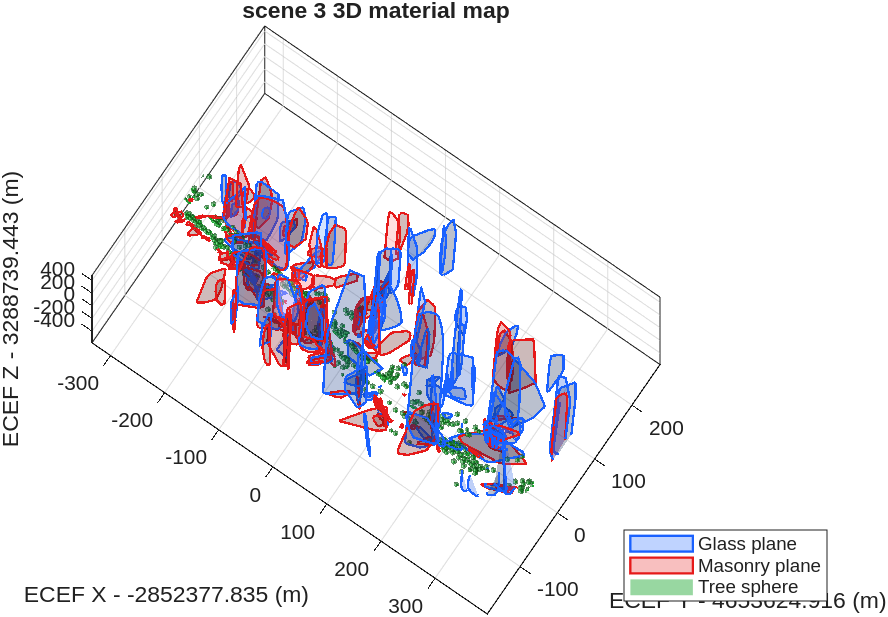}
        \par{\small (c) Point cloud clustering}
    \end{minipage}

    \caption{Three-dimensional reconstruction results for Scene~3.
    (a) Material-labeled point cloud.
    (b) Comparison between the reconstructed point cloud and LiDAR measurements.
    (c) Point cloud clustering results for scene decomposition.
    Red, blue, and green indicate masonry, glass, and tree regions, respectively.}
    \label{fig:reconstructed_map}
\end{figure*}

We first evaluate the two-dimensional material segmentation results on the three field datasets. The UrbanV2X dataset is not considered in this evaluation because its scenes contain relatively narrow roads, and buildings are often heavily occluded by trees. Masonry surfaces and glass curtain walls virtually disappear from view. The proposed method is compared with three material segmentation baselines: BFMS~\cite{xie2025bfms}, ML-DMS~\cite{upchurch2022dms}, and RMSNet~\cite{cai2022rmsnet}. BFMS is a building-facade material segmentation approach, ML-DMS uses a model pretrained on a broad indoor--outdoor material dataset, and RMSNet addresses RGB material segmentation in road scenes. For a consistent comparison, all segmentation outputs are evaluated on building surfaces after mapping the baseline material taxonomies to the same two target classes: glass and masonry. Brick, roof tile, concrete, natural stone, and engineered stone are merged into the masonry class. Mirror, metal, and windows with metal fences are merged into the glass class, following the label mapping adopted in this experiment. The two-class mean intersection over union (mIoU$_2$) is the average of the glass and masonry intersection-over-union (IoU) values.

Fig.~\ref{fig:segmentation_comparison} presents the qualitative material segmentation results, and Table~\ref{tab:material_segmentation} reports the corresponding quantitative comparison. The proposed approach achieves two-class mean intersection over union (mIoU$_2$) values of 54.58\%, 55.00\%, and 78.84\% on Urban Datasets~1, 2, and 3, respectively. These values exceed those of the baselines in each dataset. The proposed method also yields the highest glass and masonry IoU and precision among the compared methods.

The improved performance can be attributed in part to the two-stage segmentation strategy described in Section~\ref{subsec:map}. The scene branch first identifies building regions and vegetation, while the material branch focuses on glass and masonry classification within building regions. This design reduces interference from unrelated objects, such as vehicles, roads, and vegetation, and improves the separation of facade materials. In comparison, RMSNet predicts a broader range of material classes in road scenes.  From Fig.~\ref{fig:segmentation_comparison}, we can find RMSNet achieves good performance in building regions, but still has lower mIoU$_2$. It also classifies irrelevant areas, such as ground vehicles and pavement tiles. These additional labels introduce unnecessary segmentation errors and reduce the overall accuracy.

Compared with the results across the three urban scenes, the proposed method achieves relatively better performance on Urban Dataset~3. This is mainly because a subset of non-test images from Scene~3 was used for fine-tuning during training. The additional scene-specific adaptation improves the material classification performance in this scene. In contrast, Urban Datasets~1 and 2 do not include such fine-tuning data, resulting in relatively lower segmentation accuracy. The lower mIoU$_2$ values on Urban Datasets~1 and 2 also indicate that material classification remains scene-dependent. Despite this limitation, the proposed method still achieves much higher performance than the compared methods on Urban Datasets~1 and 2. These results demonstrate the effectiveness of the proposed framework.

As discussed in previous work \cite{lv2025camera3dma}, GNSS reflections mainly occur on building surfaces within a hight of 10--70 m from the receiver. Therefore, non-building regions have limited influence on multipath propagation analysis. The proposed hierarchical segmentation strategy first extracts building regions. It then performs glass/masonry classification within these regions. This strategy avoids unnecessary material classification and prevents irrelevant regions from affecting signal propagation modeling.

\subsubsection{Three-Dimensional Map Reconstruction}
\label{subsubsec:map_reconstruction}
Fig.~\ref{fig:reconstructed_map} presents the reconstructed map of Scene~3. In the material-labeled point cloud shown in Fig.~\ref{fig:reconstructed_map}(a), red, blue, and green points represent masonry, glass, and trees, respectively. Some building facades contain both red and blue points. This mixed labeling illustrates the material uncertainty considered in the proposed surface reconstruction method.
Fig.~\ref{fig:reconstructed_map}(b) compares the reconstructed building point cloud with the reference point cloud obtained from LiDAR measurements (pink points). 
Fig.~\ref{fig:reconstructed_map}(c) shows the map after point clustering and surface fitting. The fitted blue and red patches represent glass- and masonry-labeled building surfaces, while green spheres represent roadside tree crowns. 
Comparing the LiDAR and camera point clouds, we find that LiDAR point clouds are primarily concentrated in low-elevation areas on both sides of the road. This is due to limitations in detection range and FOV of the equipment. In contrast, the point cloud reconstructed from camera data covers higher areas of buildings and a wider range along both sides of the road. Therefore, LiDAR can only provide reference ground truth for low-elevation areas. Based on this characteristic, this paper evaluates the accuracy of 3D reconstruction using the point-to-surface distance from the LiDAR reference  point cloud to the camera-reconstructed building surface.
The corresponding point-to-plane errors are summarized in Table~\ref{tab:map_accuracy}.

\begin{table}[t]
\centering
\caption{Geometric accuracy of the reconstructed point clouds.  Lower values indicate better performance. }
\label{tab:map_accuracy}
\begin{tabular}{lc}
\hline
\textbf{Dataset}  & \textbf{RMSE (m)$\downarrow$} \\
\hline
Urban Dataset 1     & 2.583 \\
Urban Dataset 2      & 1.739 \\
Urban Dataset 3      & 2.447 \\
UrbanV2X  & 2.686 \\
\hline
\end{tabular}
\end{table}

Table~\ref{tab:map_accuracy} reports point-to-plane RMSE values of 2.583, 1.739, 2.447, and 2.686~m for Urban Datasets~1--3 and UrbanV2X, respectively. In previous study \cite{lv2025camera3dma}, the allowable 3D reconstruction translation error for ray-tracing-based multipath estimation was set to 3~m. All the reported RMSE values are below this threshold, suggesting that the reconstructed maps provide sufficient geometric accuracy for the intended application. The results indicate that visually coherent surface reconstruction does not eliminate geometric uncertainty. At the scale of building boundaries and reflection points, geometry deviations can affect line-of-sight intersection tests, edge proximity, and the validity of specular paths. Accordingly, the reconstruction results motivate the finite-boundary support and geometric-uncertainty treatment used in the propagation model. 

\subsubsection{Propagation-State Classification}
\label{subsubsec:propagation_classification}

\begin{figure}[pos=htbp]
  \centering
  \includegraphics[
      width=0.96\columnwidth,
      height=0.25\textheight,
      keepaspectratio
  ]{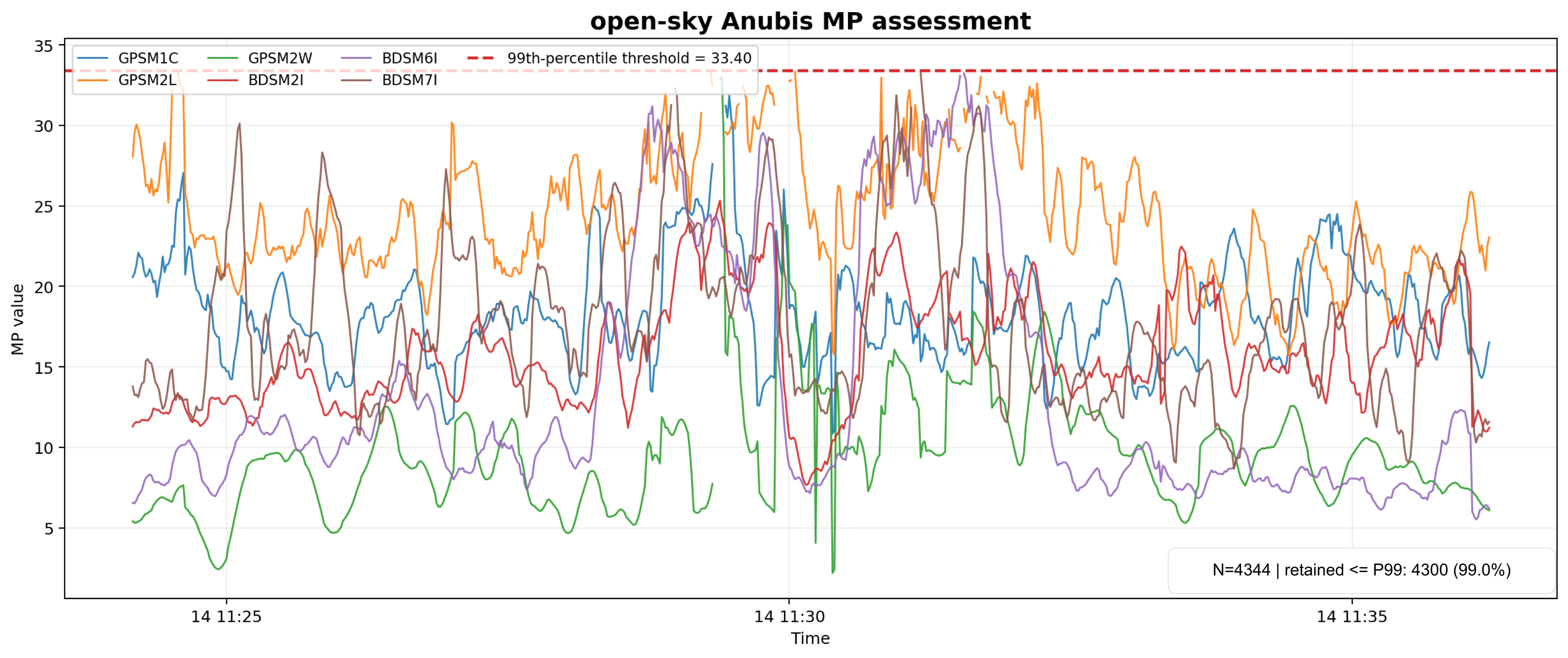}
  \caption{MP assessment in open-sky conditions.}
  \label{fig:open-sky}
\end{figure}

We next assess the ray-tracing-based classification of normal and anomalous GNSS observations. The MP indicator provided by GNSS quality-control software, such as Anubis \cite{bibAnubis}, is used to construct reference labels.  An initial open-sky experiment showed that approximately 99\% of the MP values were below 33.4, as shown in Fig.~\ref{fig:open-sky}. We therefore use the MP threshold of 33.4: measurements with MP $>33.4$ are labeled anomalous, and the remaining measurements are labeled normal. This threshold is applied consistently across the datasets.

The proposed method is first compared with three baselines: a representative 3DMA approach based on shadow matching ~\cite{Groves2011ShadowMatching} as summarized in Table~\ref{tab:shadow_matching}, and two conventional ray-tracing approaches. The shadow-matching baseline evaluates satellite visibility using building geometry and accounts for diffraction around building edges. However, it does not explicitly model vegetation attenuation or coexisting reflected paths. In contrast, the proposed detector considers multiple propagation states, including LOS, diffraction, reflection and vegetation obstruction. It also incorporates material information and environmental evidence to identify potentially contaminated signals.  The two ray-tracing configurations consider reflection alone (R) or both reflection and diffraction (R+D). They also serve as ablation settings in Table~\ref{tab:classification_ablation}.

\begin{table}[t]
\centering
\caption{Propagation-state classification: comparison with shadow matching (\%).}
\label{tab:shadow_matching}
\setlength{\tabcolsep}{3pt}
\begin{tabular}{llcccc}
\hline
Dataset & Method & Acc$\uparrow$ & Prec$\uparrow$ & Rec$\uparrow$ & F1$\uparrow$ \\
\hline
Urban Dataset 1 & Shadow matching
     & 66.67 & \textbf{100.00} & 3.45 & 6.67 \\
     & Proposed
     & \textbf{72.38} & 57.07 & \textbf{80.69} & \textbf{66.86} \\
\hline
Urban Dataset 2 & Shadow matching
     & 48.82 & \textbf{63.33} & 2.62 & 5.04 \\
     & Proposed
     & \textbf{62.12} & 58.74 & \textbf{90.06} & \textbf{71.10} \\
\hline
Urban Dataset 3 & Shadow matching
     & 57.47 & \textbf{100.00} & 1.09 & 2.15 \\
     & Proposed
     & \textbf{58.13} & 50.73 & \textbf{92.09} & \textbf{65.42} \\
\hline
UrbanV2X & Shadow matching
     & 51.96 & 23.08 & 7.14 & 10.91 \\
     & Proposed
     & \textbf{95.10} & \textbf{93.02} & \textbf{95.24} & \textbf{94.12} \\
\hline
\end{tabular}
\end{table}

\begin{table}[t]
\centering
\caption{Ablation study of propagation-state classification
rules across four datasets (\%).}
\label{tab:classification_ablation}
\setlength{\tabcolsep}{4pt}
\renewcommand{\arraystretch}{1.10}

\resizebox{\columnwidth}{!}{%
\begin{tabular}{llrrrr}
\hline
Dataset & Rule combination$\uparrow$ 
& Acc$\uparrow$ & Prec$\uparrow$ & Rec$\uparrow$ & F1$\uparrow$ \\
\hline

\multirow{6}{*}{Urban Dataset 1}
& R
& 71.19 & 58.11 & 59.31 & 58.70 \\
& R + D
& \textbf{79.29} & \textbf{79.00} & 54.48 & 64.49 \\
& R + Tree
& 73.57 & 61.97 & 60.69 & 61.32 \\
& R + D + Tree
& 76.67 & 67.41 & 62.76 & 65.00 \\
& R + D + LD + Tree
& 73.33 & 61.70 & 60.00 & 60.84 \\
& \shortstack[l]{R + D + LD + Tree\\+ Reflection}
& 72.38 & 57.07 & \textbf{80.69} & \textbf{66.86} \\
\hline

\multirow{6}{*}{Urban Dataset 2}
& R
& 59.26 & 78.10 & 29.56 & 42.89 \\
& R + D
& 59.26 & 78.10 & 29.56 & 42.89 \\
& R + Tree
& 59.90 & 78.01 & 31.35 & 44.73 \\
& R + D + Tree
& 59.47 & \textbf{78.34} & 29.97 & 43.36 \\
& R + D + LD + Tree
& 60.04 & 72.12 & 37.15 & 49.04 \\
& \shortstack[l]{R + D + LD + Tree\\+ Reflection}
& \textbf{62.12} & 58.74 & \textbf{90.06} & \textbf{71.10} \\
\hline

\multirow{6}{*}{Urban Dataset 3}
& R
& 49.93 & 46.09 & \textbf{96.74} & 62.43 \\
& R + D
& 51.60 & 46.23 & 77.05 & 57.79 \\
& R + Tree
& 56.73 & 49.79 & 74.42 & 59.66 \\
& R + D + Tree
& 57.33 & 50.28 & 69.15 & 58.22 \\
& R + D + LD + Tree
& \textbf{59.40} & \textbf{52.26} & 64.50 & 57.74 \\
& \shortstack[l]{R + D + LD + Tree\\+ Reflection}
& 58.13 & 50.73 & 92.09 & \textbf{65.42} \\
\hline

\multirow{6}{*}{UrbanV2X}
& R
& 58.82 & 0.00 & 0.00 & 0.00 \\
& R + D
& 64.71 & \textbf{100.00} & 14.29 & 25.00 \\
& R + Tree
& 57.84 & 0.00 & 0.00 & 0.00 \\
& R + D + Tree
& 58.82 & 0.00 & 0.00 & 0.00 \\
& R + D + LD + Tree
& 74.51 & \textbf{100.00} & 38.10 & 55.17 \\
& \shortstack[l]{R + D + LD + Tree\\+ Reflection}
& \textbf{95.10} & 93.02 & \textbf{95.24} & \textbf{94.12} \\
\hline

\end{tabular}%
}
\end{table}

As shown in Table~\ref{tab:shadow_matching}, shadow matching exhibits consistently low recall across all four datasets, indicating that most anomalous observations are missed. In contrast, the proposed method(R + D + LD + Tree + Reflection), integrating R, D, LD, vegetation, and coexisting reflection information, substantially improves recall and F1 scores. Among Urban Datasets~1--3, the proposed method achieves higher accuracy, recall and F1 scores in all datasets. In particular, on UrbanV2X, it demonstrates more balanced anomaly detection performance.

Table~\ref{tab:classification_ablation} demonstrates the effectiveness of combining multiple propagation rules for anomaly detection.  The diffraction and vegetation rules also contribute to classification performance. The propagation-state D rule improves precision on Urban Dataset~1, while LD improves F1 on Urban Dataset~2 and UrbanV2X. Adding the tree rule improves F1 on Urban Dataset~1. This suggests that the improvements vary depending on the scenes. And for the full configuration, it achieves the highest F1 score across all four datasets, indicating a better balance between precision and recall. In particular, adding the reflection rule to R+D+LD+Tree improves F1 on all datasets, respectively. These improvements highlight the importance of considering coexisting reflected paths in urban GNSS environments.

\begin{figure}[pos=htbp]
    \centering

    \begin{minipage}[t]{0.48\columnwidth}
        \centering
        \includegraphics[
            width=\linewidth,
            height=0.23\textheight,
            keepaspectratio
        ]{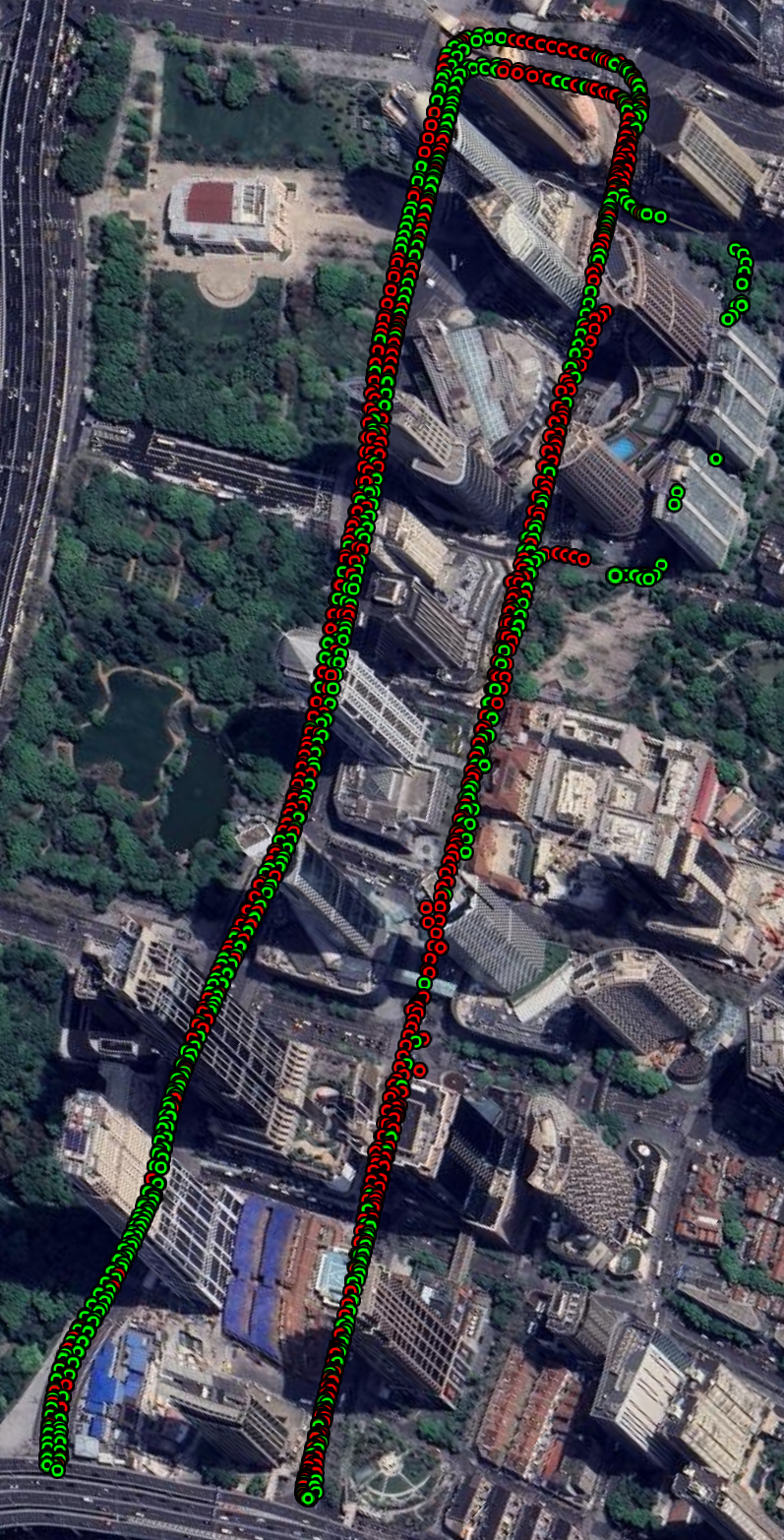}
        \par{\small (a)}
    \end{minipage}
    \hfill
    \begin{minipage}[t]{0.48\columnwidth}
        \centering
        \includegraphics[
            width=\linewidth,
            height=0.23\textheight,
            keepaspectratio
        ]{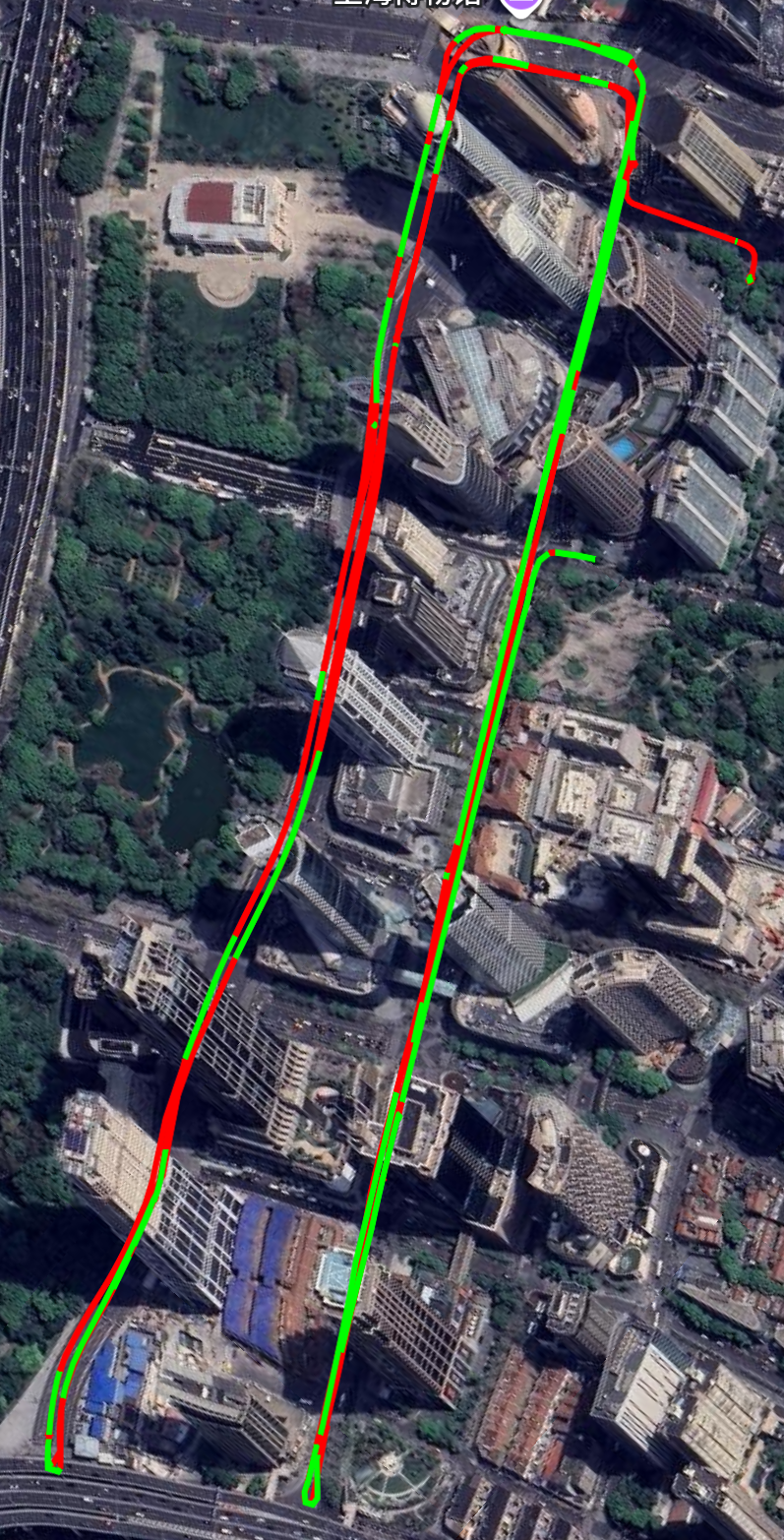}
        \par{\small (b)}
    \end{minipage}

    \caption{Spatial distributions of normal (green)
    and anomalous (red) GNSS observations in Scene~2.
    (a) Proposed classification based on R, D, LD,
    tree attenuation, and reflection coexistence.
    (b) MP-based reference labels (MP $>33.4$).}
    \label{fig:anomaly_map}
\end{figure}

Fig.~\ref{fig:anomaly_map} compares the spatial distributions of anomalous observations identified by the proposed method and the MP-based reference labels in Scene~2. Both show anomalous observations along the experimental route.

\subsubsection{Propagation-Conditioned Residual Distribution Analysis}
\label{subsubsec:residual_distribution}

To examine the statistical characteristics of heavy-tailed GNSS errors, we take Urban Dataset~2 as an example to analyze both the aggregated pseudorange residuals and the residuals associated with different propagation states. A total of 15,044 residuals are used for both analyses, comprising 14,322, 186, 222, and 314 samples assigned to $L$, $LD$, $D$, and $R$, respectively. Gaussian and Student's-$t$ distributions are fitted to aggregated residuals and to each propagation state. Fit quality is evaluated using the tail-weighted Anderson--Darling (AD) statistic, 99th-percentile (P99) tail prediction error, 99\% coverage error (CE99), negative log-likelihood per sample (NLL/sample), and cumulative distribution function (CDF) discrepancy (CDF-D). Lower values indicate better performance.

\begin{figure}[pos=htbp]
\centering
\includegraphics[width=\columnwidth,keepaspectratio]{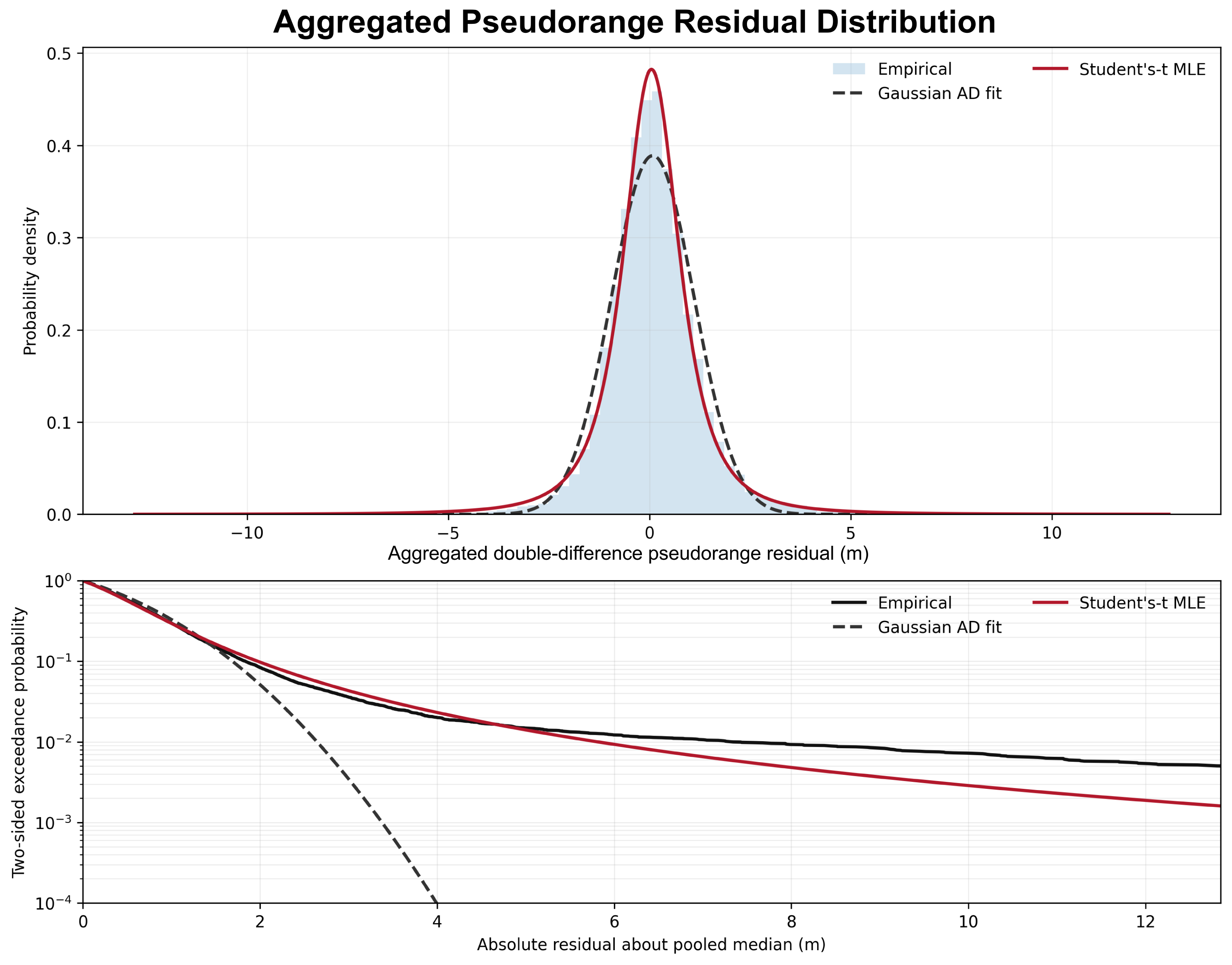}
\caption{aggregated pseudorange residual distribution without propagation-state conditioning on Urban Dataset~2. The upper panel shows the actual density along with Gaussian and Student's-t distribution fits. The lower panel compares the two-sided outlier probabilities on a log scale.}
\label{fig:pooled_residuals}
\end{figure}

\begin{figure*}[pos=tp]
\centering
\includegraphics[width=0.94\textwidth,height=0.70\textheight,keepaspectratio]{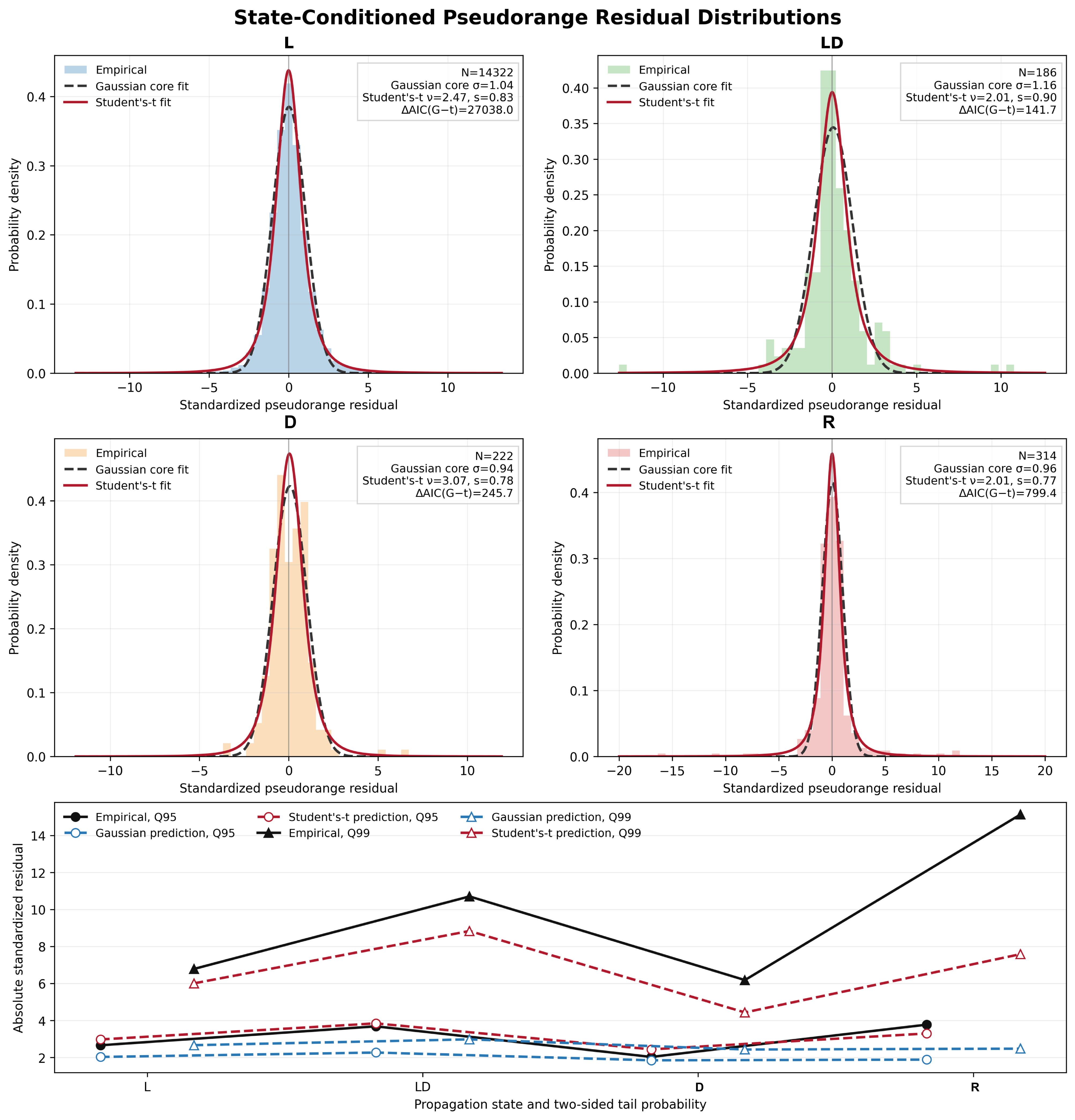}
\caption{State-conditioned pseudorange residual distribution analysis on Urban Dataset~2. The four upper panels show standardized residuals for the $L$, $LD$, $D$, and $R$ states with Gaussian and Student's-$t$ fits. The lower panel compares empirical and predicted two-sided residual-magnitude quantiles.}
\label{fig:state_conditioned_residuals}
\end{figure*}

\begin{table}[t]
\centering
\caption{Residual-distribution fitting results on Urban Dataset~2.}
\label{tab:residual_distribution_fit}
\setlength{\tabcolsep}{3pt}
\renewcommand{\arraystretch}{1.12}
\footnotesize
\resizebox{\columnwidth}{!}{%
\begin{tabular}{lccccc}
\hline
\makecell[c]{Model}
& \makecell[c]{Tail-weighted\\AD$\downarrow$}
& \makecell[c]{P99 tail\\error (m)$\downarrow$}
& \makecell[c]{CE99$\downarrow$}
& \makecell[c]{NLL/\\sample$\downarrow$}
& \makecell[c]{CDF-D$\downarrow$} \\
\hline

\multicolumn{6}{l}{\textit{A. Aggregated fit}} \\
Gaussian 
& 112.7696 & 4.6801 & 0.036262 & 5.17310 & 0.030993 \\
Student's-$t$ 
& \textbf{14.1079} & \textbf{1.2438}
& \textbf{0.001832} & \textbf{1.56428}
& \textbf{0.018772} \\
\hline

\multicolumn{6}{l}{\textit{B. Four-state fit}} \\
Gaussian 
& 96.6700 & 3.7321 & 0.033406 & 5.28209 & 0.029060 \\
Student's-$t$ 
& \textbf{13.5992} & \textbf{0.8704}
& \textbf{0.002231} & \textbf{1.56131}
& \textbf{0.018343} \\
\hline

\multicolumn{6}{l}{\textit{C. Student's-$t$ conditioning ablation}} \\
aggregated Student's-$t$
& 14.1079 & 1.2438 & \textbf{0.001832}
& 1.56428 & 0.018772 \\
Four-state Student's-$t$
& \textbf{13.5992} & \textbf{0.8704}
& 0.002231 & \textbf{1.56131}
& \textbf{0.018343} \\
\hline
\end{tabular}%
}
\end{table}

Fig.~\ref{fig:pooled_residuals} shows a clear residual peak and pronounced tails on Urban Dataset~2. The Gaussian fit underestimates the observed tail probabilities, whereas Student's-$t$ better follows the empirical exceedance curve. As shown in Table~\ref{tab:residual_distribution_fit}, Student's-$t$ also achieves lower tail-weighted AD, P99 tail error, and CE99 than the reported Gaussian fit. The four-state distributions in Fig.~\ref{fig:state_conditioned_residuals} show similar heavy-tailed behavior. The fitted Student's-$t$ degrees of freedom are 2.47, 2.01, 3.07, and 2.01 for $L$, $LD$, $D$, and $R$, respectively. These estimates are consistent with heavy tails, but the smaller sample sizes in $LD$, $D$, and $R$ make their fitted parameters less certain.

To evaluate the benefit of propagation-state conditioning, panel C of Table~\ref{tab:residual_distribution_fit} compares aggregated and four-state Student's-$t$ models using the same residual samples from Urban Dataset~2. The four-state model achieves better performance in most evaluation metrics. In particular, it reduces the P99 tail prediction error by 30.0\%, indicating a substantial improvement in extreme residual modeling. Tail-weighted AD, NLL per sample, and CDF-D also decrease, suggesting a better overall fit to the empirical distribution. These results indicate that a single aggregated distribution cannot fully capture the propagation-dependent characteristics of GNSS residual errors, highlighting the importance of four-state propagation-conditioned Student's-$t$ modeling for accurate heavy-tailed error characterization.

\subsubsection{Positioning Accuracy}
\label{subsubsec:positioning_accuracy}

Finally, we compare four positioning configurations. \emph{Prior} denotes the input positioning solution before propagation-conditioned optimization. \emph{Gaussian--Huber}~\cite{Chi2023GICILIB} applies Huber robust weighting to residuals under a Gaussian measurement-error model, reducing the influence of large innovations without assigning them to specific propagation mechanisms. \emph{GMM} replaces a single Gaussian residual model with a mixture of Gaussian components to accommodate non-Gaussian observation errors. \emph{Proposed} combines the reconstructed geometry and material information with propagation-state-conditioned Student's-$t$ mixture likelihoods, vegetation and diffraction uncertainty, and shared-reference-satellite dependence in the DD observations.

\begin{figure*}[pos=tp]
    \centering

    \begin{minipage}[t]{0.48\textwidth}
        \centering
        \includegraphics[
            width=\linewidth,
            height=0.30\textheight,
            keepaspectratio
        ]{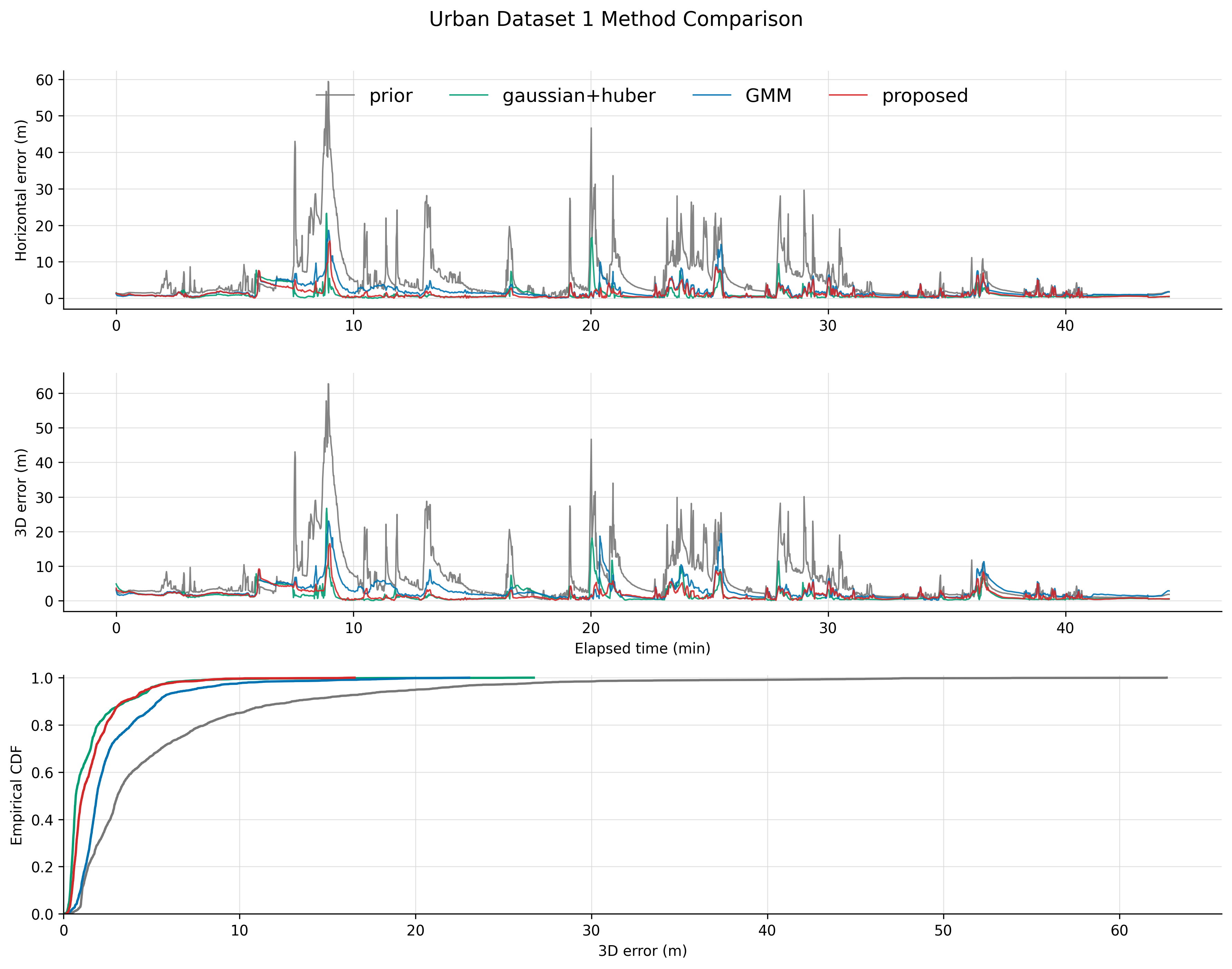}
        \par\smallskip
        \textbf{(a)} Urban Dataset 1
    \end{minipage}
    \hfill
    \begin{minipage}[t]{0.48\textwidth}
        \centering
        \includegraphics[
            width=\linewidth,
            height=0.30\textheight,
            keepaspectratio
        ]{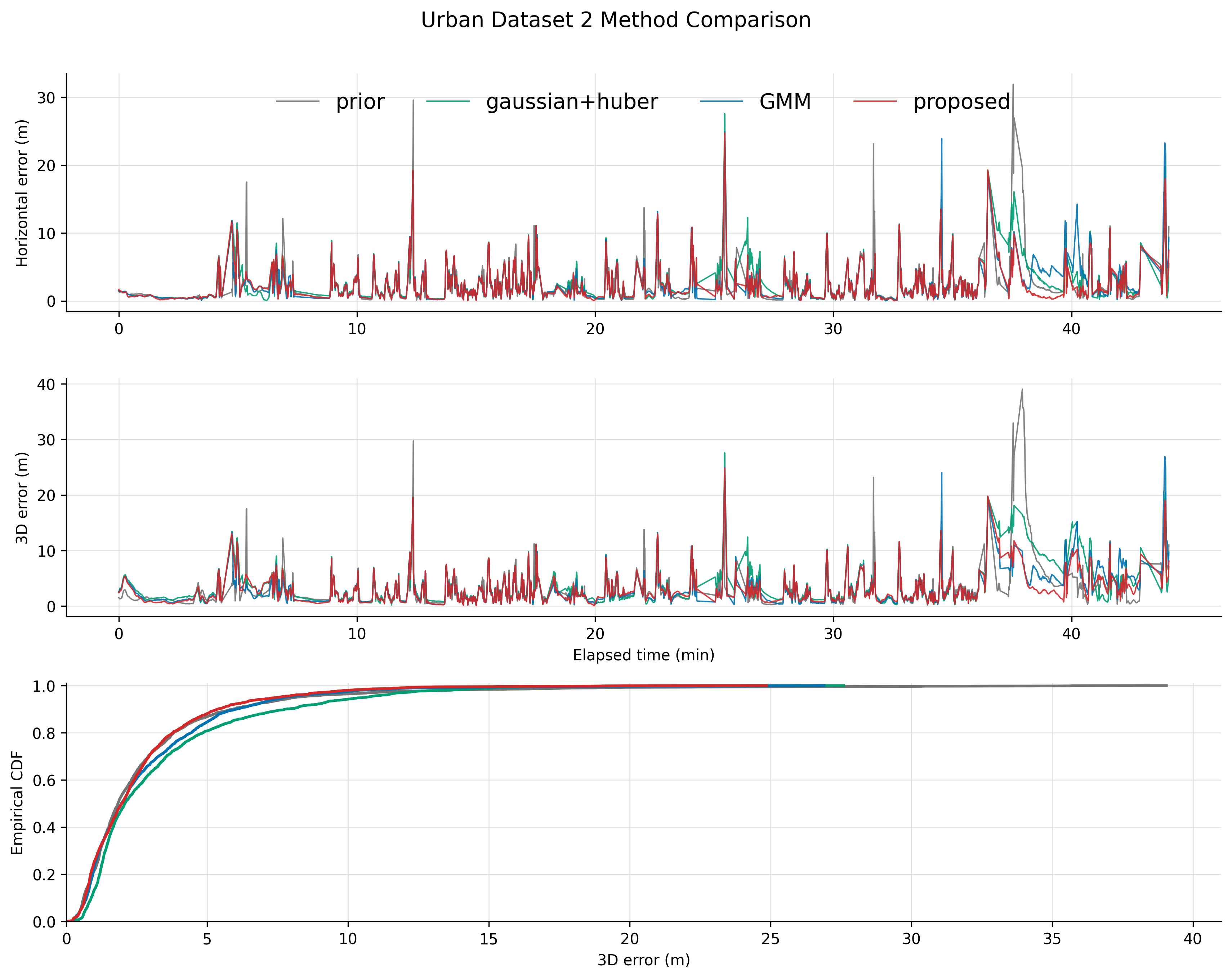}
        \par\smallskip
        \textbf{(b)} Urban Dataset 2
    \end{minipage}

    \vspace{1mm}

    \begin{minipage}[t]{0.48\textwidth}
        \centering
        \includegraphics[
            width=\linewidth,
            height=0.30\textheight,
            keepaspectratio
        ]{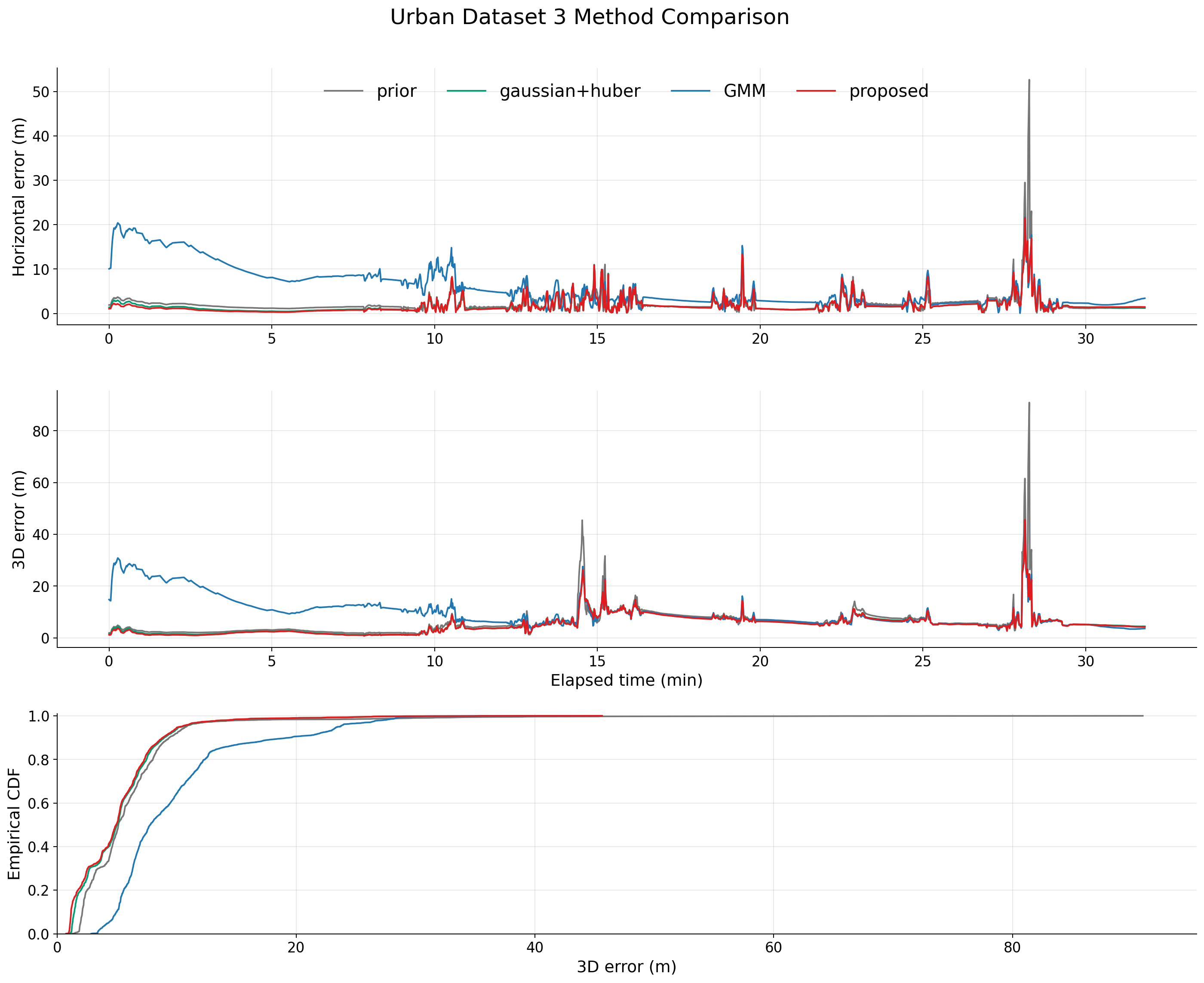}
        \par\smallskip
        \textbf{(c)} Urban Dataset 3
    \end{minipage}
    \hfill
    \begin{minipage}[t]{0.48\textwidth}
        \centering
        \includegraphics[
            width=\linewidth,
            height=0.30\textheight,
            keepaspectratio
        ]{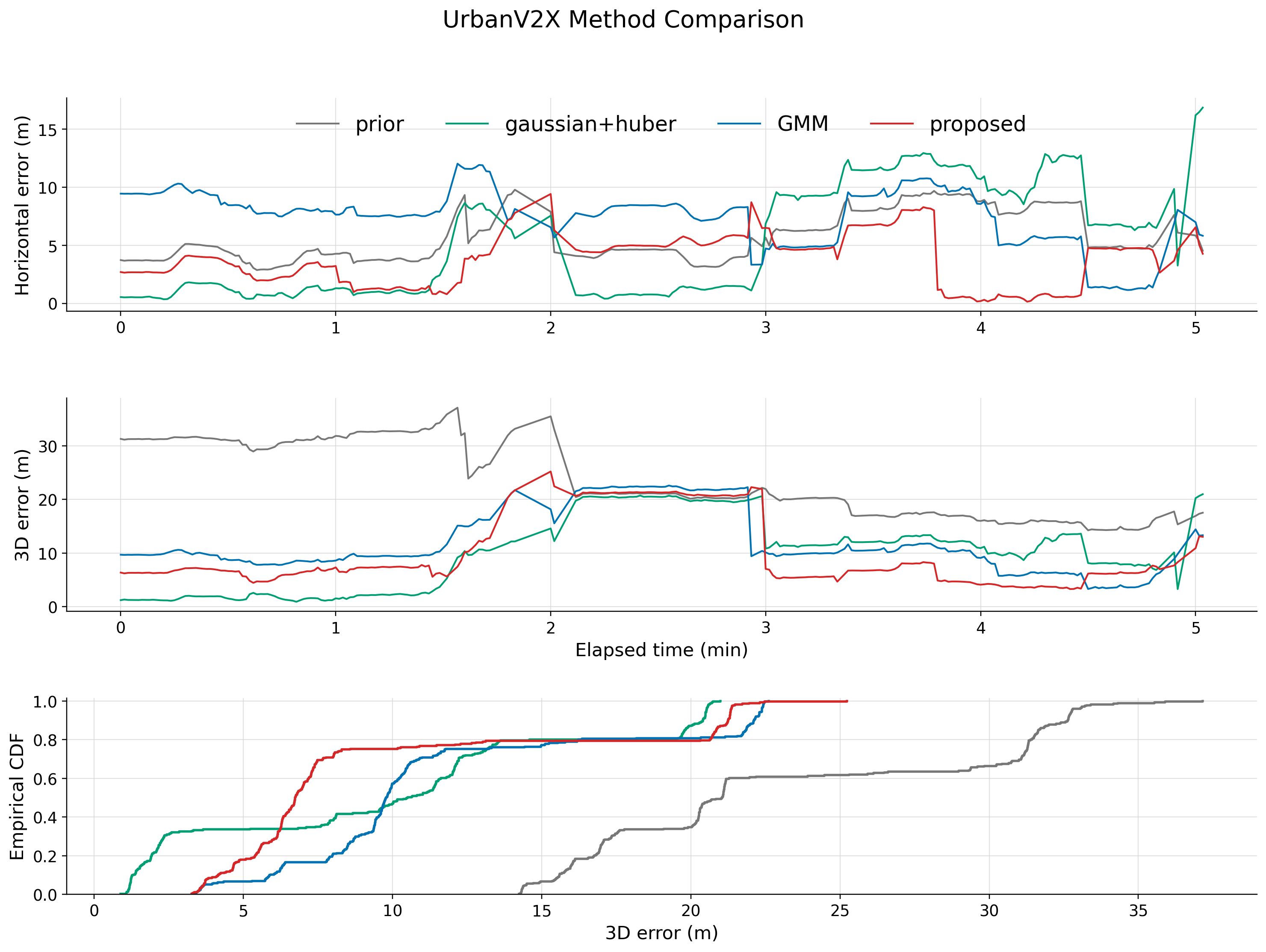}
        \par\smallskip
        \textbf{(d)} UrbanV2X
    \end{minipage}

    \caption{Positioning error comparison across four datasets:
    (a) Urban Dataset 1, (b) Urban Dataset 2,
    (c) Urban Dataset 3, and (d) UrbanV2X.
    Each panel presents the horizontal positioning error,
    3D positioning error, and empirical CDF of 3D positioning
    error from top to bottom.}

    \label{fig:position_error_comparison}
\end{figure*}

Fig.~\ref{fig:position_error_comparison} compares the time histories of horizontal and 3D position errors and their empirical 3D error CDFs for four datasets. Table~\ref{tab:position_accuracy} reports horizontal RMSE and 95th-percentile (P95) error, vertical RMSE, and 3D RMSE, P95, and maximum errors. These metrics assess overall mean-square positioning accuracy alongside the high-error tail.

\begin{table*}[t]
\centering
\caption{Positioning error statistics for different estimation methods (m).}
\label{tab:position_accuracy}
\setlength{\tabcolsep}{5pt}
\begin{tabular}{llcccccc}
\hline
\textbf{Dataset$\downarrow$} & \textbf{Method$\downarrow$} &
\textbf{H RMSE$\downarrow$} & \textbf{H P95$\downarrow$} &
\textbf{V RMSE$\downarrow$} & \textbf{3D RMSE$\downarrow$} &
\textbf{3D P95$\downarrow$} & \textbf{3D Max$\downarrow$} \\
\hline

Urban Dataset 1 & Prior
& 8.523 & 19.612 & 3.951 & 9.394 & 21.138 & 62.690 \\

& Gaussian--Huber
& \textbf{1.737} & 4.131 & 1.624 & 2.378 & 4.874 & 26.724 \\

& GMM
& 2.718 & 5.273 & 2.673 & 3.812 & 7.351 & 23.045 \\

& Proposed
& 1.873 & \textbf{3.987} & \textbf{1.386}
& \textbf{2.330} & \textbf{4.800} & \textbf{16.539} \\
\hline

Urban Dataset 2 & Prior
& 3.539 & 6.804 & 2.940 & 4.601 & 8.154 & 39.054 \\

& Gaussian--Huber
& 3.469 & 7.469 & 3.087 & 4.644 & 10.619 & 27.597 \\

& GMM
& 3.355 & 6.487 & 2.170 & 3.996 & 7.740 & 26.900 \\

& Proposed
& \textbf{2.979} & \textbf{6.332}
& \textbf{2.007} & \textbf{3.592}
& \textbf{7.496} & \textbf{24.858} \\
\hline

Urban Dataset 3 & Prior
& 3.376 & 4.726 & 7.294 & 8.038 & 10.792 & 90.911 \\

& Gaussian--Huber
& 2.514 & 4.821 & 5.922 & 6.434 & 10.426 & 45.624 \\

& GMM
& 7.376 & 16.052 & 8.765 & 11.455 & 23.564 & \textbf{45.498} \\

& Proposed
& \textbf{2.483} & 4.805 & \textbf{5.827}
& \textbf{6.334} & \textbf{10.278} & 45.631 \\
\hline

UrbanV2X & Prior
& 5.999 & 9.340 & 23.542 & 24.294
& 32.776 & 37.159 \\

& Gaussian--Huber
& 7.090 & 12.690 & 9.474 & 11.833
& 20.516 & \textbf{20.992} \\

& GMM
& 8.028 & 10.964 & \textbf{8.817}
& 11.924 & \textbf{18.046} & 22.288 \\

& Proposed
& \textbf{4.257} & \textbf{7.320}
& 10.467 & \textbf{11.300}
& 21.337 & 25.233 \\
\hline

\end{tabular}
\end{table*}

The proposed method achieves the lowest 3D RMSE of the compared solutions on all four datasets (Table~\ref{tab:position_accuracy}). 
On Urban Dataset 1, the proposed method improves five of the six reported metrics over Gaussian–Huber and all six metrics over GMM. Although Gaussian–Huber has a lower horizontal RMSE, the difference is very slight. 
On Urban Dataset~2, all of six error metrics have the lowest value than Gaussian--Huber and GMM. On Urban Dataset 3, the proposed method improves five of the six reported error metrics over Gaussian–Huber, while their maximum 3D errors are nearly identical. Compared with GMM, the improvements in H RMSE and 3D RMSE are particularly marked, and its maximum error is comparable to that of these two statistical baseline methods. The UrbanV2X results show that the proposed method achieves the lowest 3D RMSE and horizontal RMSE, indicating the best overall positioning performance in terms of average errors. In all, the mean performance in 3D RMSE and horizontal RMSE confirms the effectiveness of the proposed method in improving the overall positioning accuracy.

We also conduct a positioning ablation study in which one propagation/error-modeling component is changed at a time and the remaining configuration is retained. \emph{Without diffraction} disables the diffraction-specific treatment associated with edge-affected LD/D propagation. \emph{Uniform material} removes the glass-versus-masonry distinction in the material-dependent reflection model by using material-independent properties. \emph{Without vegetation} (labeled \emph{No tree} in the figures) omits the tree-path attenuation and associated weight adjustment. \emph{Without shared DD} removes the explicit shared reference-satellite error treatment in the joint double-difference likelihood. \emph{Proposed} retains all these components.

\begin{figure*}[pos=tp]
    \centering

    \begin{minipage}[t]{0.48\textwidth}
        \centering
        \includegraphics[
            width=\linewidth,
            height=0.30\textheight,
            keepaspectratio
        ]{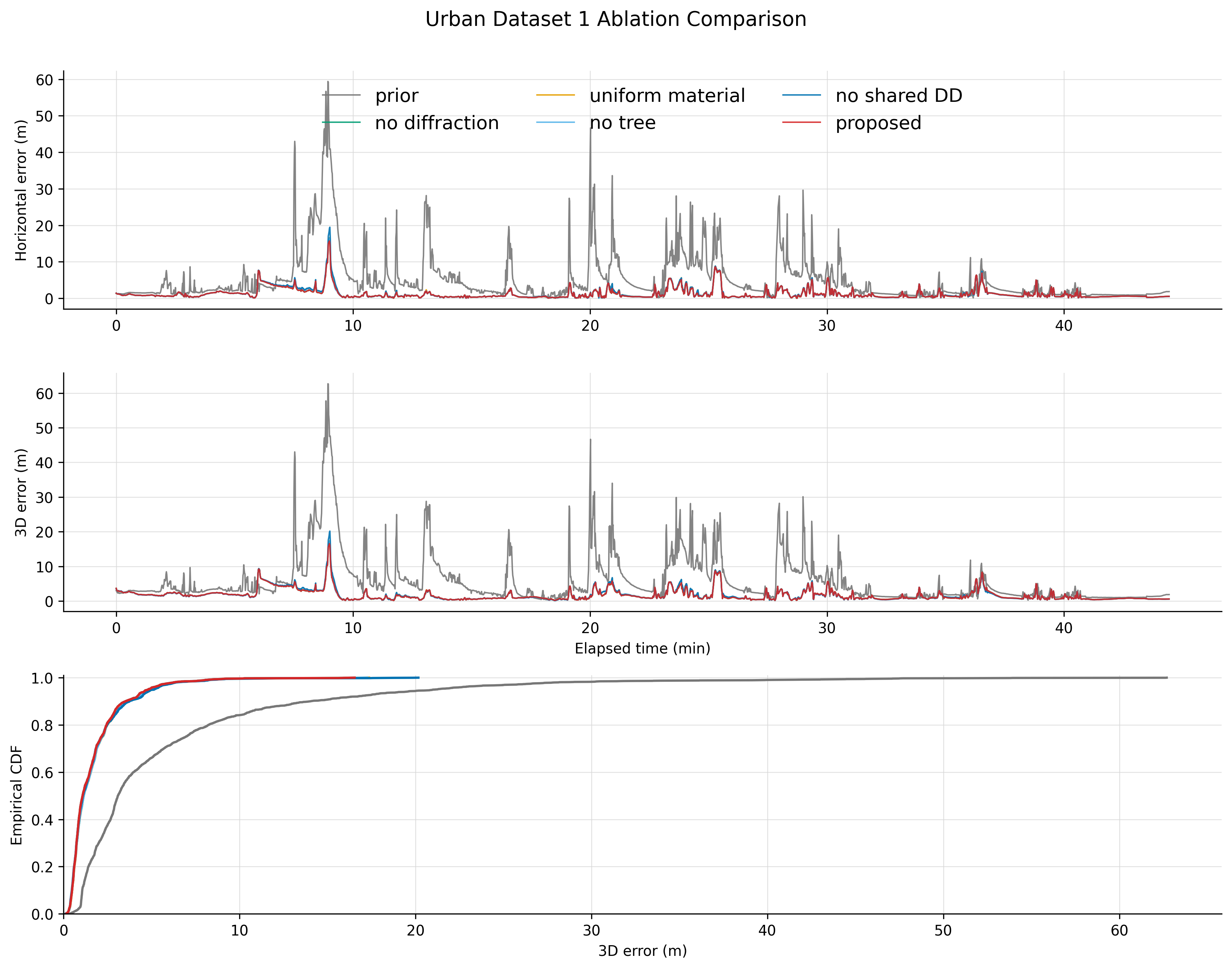}
        \par\smallskip
        \textbf{(a)} Urban Dataset 1
    \end{minipage}
    \hfill
    \begin{minipage}[t]{0.48\textwidth}
        \centering
        \includegraphics[
            width=\linewidth,
            height=0.30\textheight,
            keepaspectratio
        ]{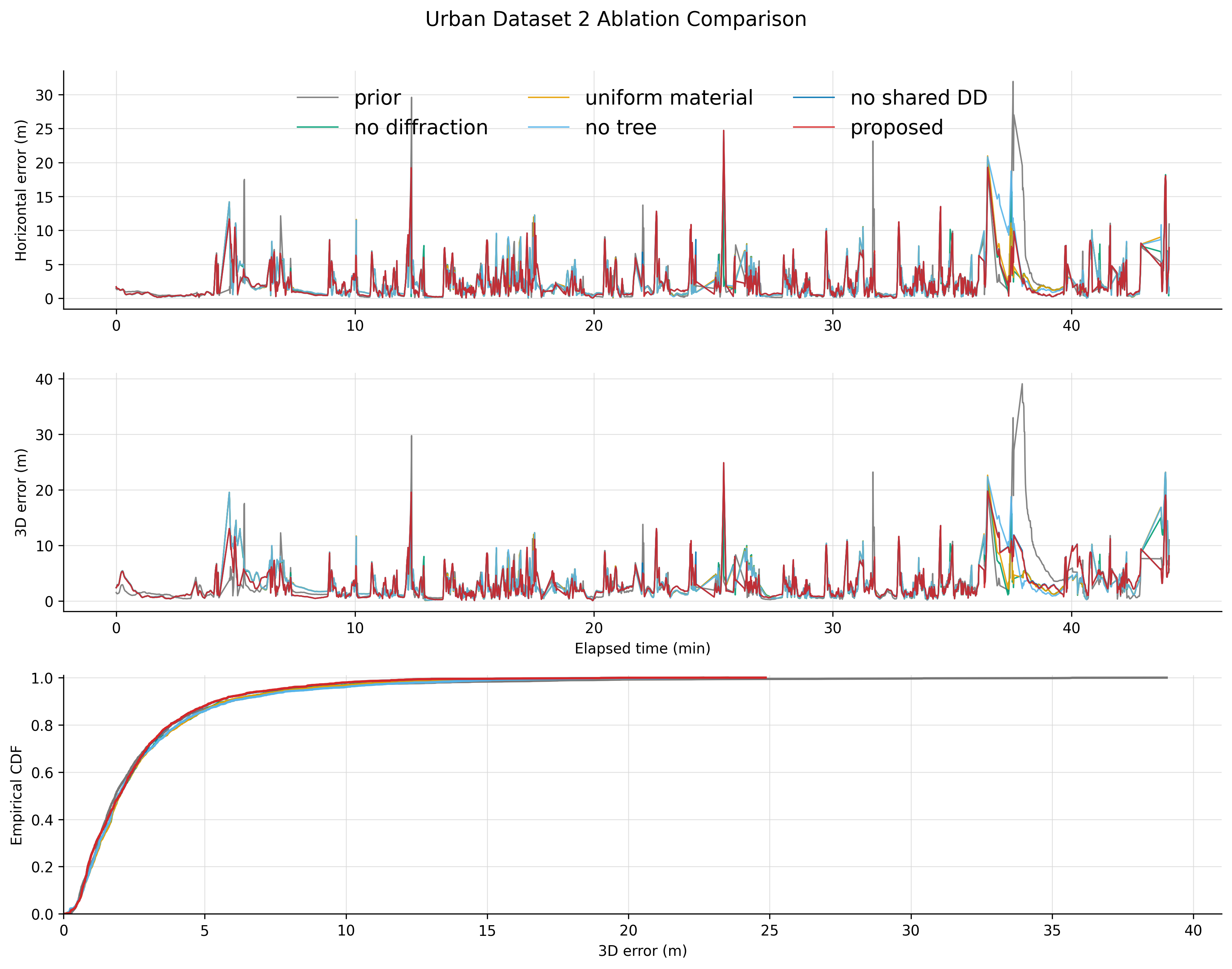}
        \par\smallskip
        \textbf{(b)} Urban Dataset 2
    \end{minipage}

    \vspace{1mm}

    \begin{minipage}[t]{0.48\textwidth}
        \centering
        \includegraphics[
            width=\linewidth,
            height=0.30\textheight,
            keepaspectratio
        ]{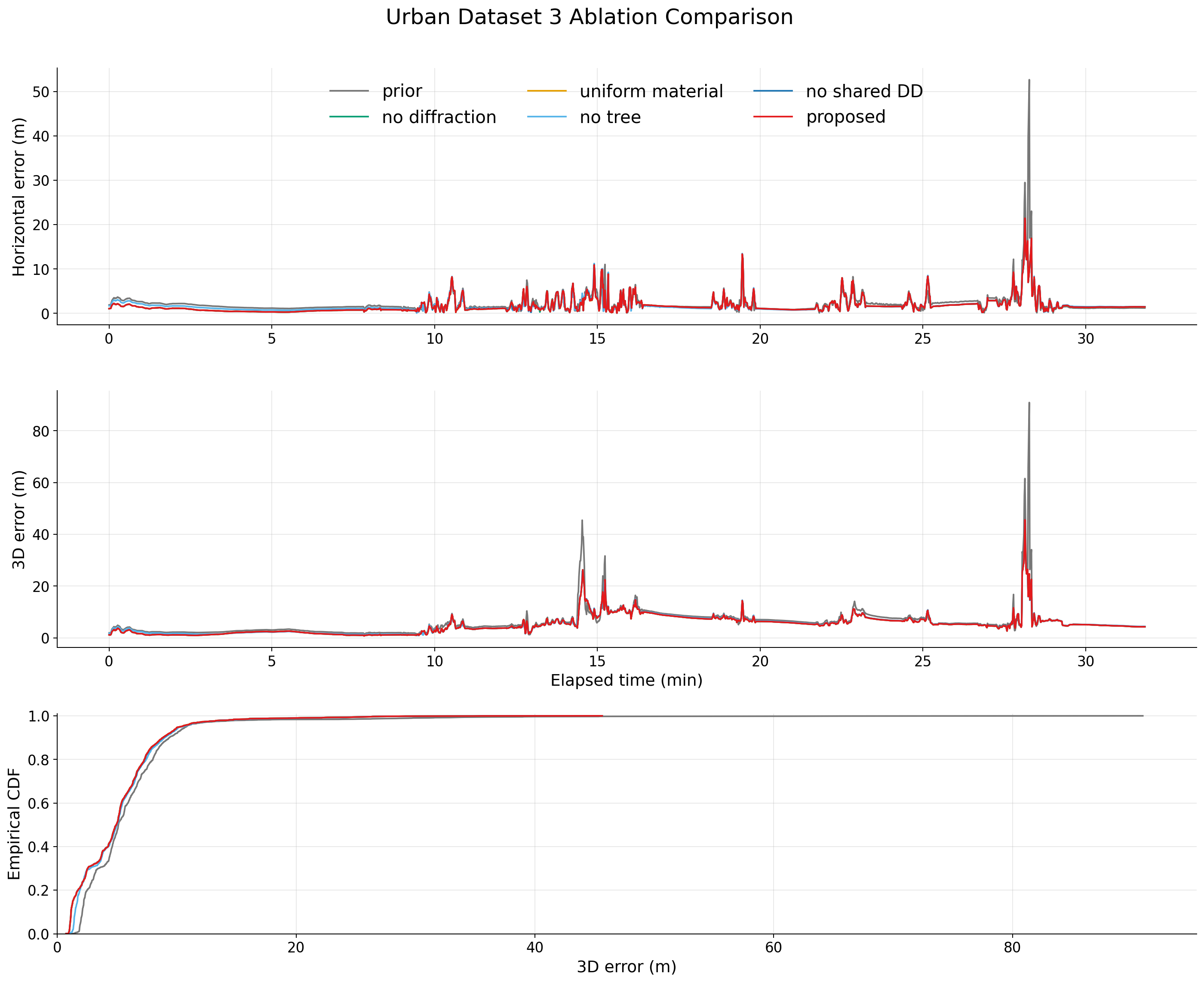}
        \par\smallskip
        \textbf{(c)} Urban Dataset 3
    \end{minipage}
    \hfill
    \begin{minipage}[t]{0.48\textwidth}
        \centering
        \includegraphics[
            width=\linewidth,
            height=0.30\textheight,
            keepaspectratio
        ]{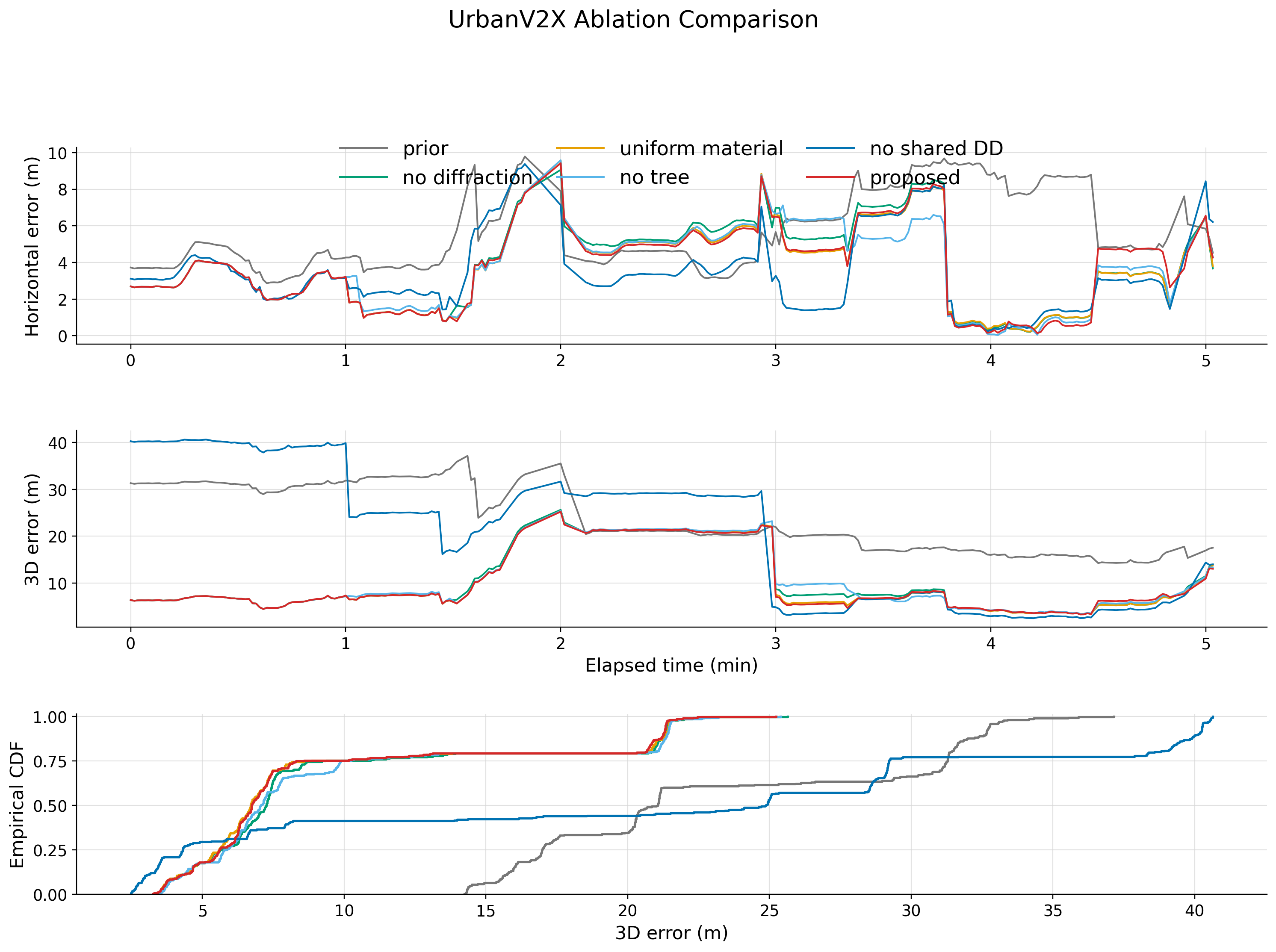}
        \par\smallskip
        \textbf{(d)} UrbanV2X
    \end{minipage}

    \caption{Positioning ablation results across four datasets:
    (a) Urban Dataset 1, (b) Urban Dataset 2,
    (c) Urban Dataset 3, and (d) UrbanV2X.
    Each panel presents the horizontal positioning error,
    3D positioning error, and empirical CDF of 3D positioning
    error.}
    \label{fig:position_ablation}
\end{figure*}

\begin{table*}[t]
\centering
\caption{Ablation study of the proposed positioning framework on different datasets (m).}
\label{tab:position_ablation}
\setlength{\tabcolsep}{3.5pt}
\begin{tabular}{llcccccc}
\hline
\textbf{Dataset} & \textbf{Configuration}
& \textbf{H RMSE$\downarrow$}
& \textbf{H P95$\downarrow$}
& \textbf{V RMSE$\downarrow$}
& \textbf{3D RMSE$\downarrow$}
& \textbf{3D P95$\downarrow$}
& \textbf{3D Max$\downarrow$} \\
\hline

Urban Dataset 1 & Prior
& 8.523 & 19.612 & 3.951 & 9.394 & 21.138 & 62.690 \\

& Without diffraction
& 1.882 & 4.014 & 1.390 & 2.339 & 4.812
& 16.539 \\

& Uniform material
& 1.966 & 4.128 & 1.425 & 2.428 & 4.992 & 17.361 \\

& Without vegetation
& 1.950 & 4.105 & 1.423 & 2.414 & 4.948 & 17.252 \\

& Without shared DD
& 2.047 & 4.214 & 1.402 & 2.481 & 5.136 & 20.165 \\

& Proposed
& \textbf{1.873} & \textbf{3.987}
& \textbf{1.386} & \textbf{2.330}
& \textbf{4.800} & \textbf{16.539} \\
\hline

Urban Dataset 2 & Prior
& 3.539 & 6.804 & 2.940 & 4.601 & 8.154 & 39.054 \\

& Without diffraction
& 3.051 & 6.576 & 2.447 & 3.911 & 7.829
& \textbf{22.644} \\

& Uniform material
& 3.100 & 6.727 & 2.515 & 3.992 & 8.210 & 23.496 \\

& Without vegetation
& 3.305 & 7.049 & 2.465 & 4.123 & 8.824 & 23.518 \\

& Without shared DD
& 2.984 & 6.373 & 2.032 & 3.610 & 7.585 & 24.844 \\

& Proposed
& \textbf{2.979} & \textbf{6.332}
& \textbf{2.007} & \textbf{3.592}
& \textbf{7.496} & 24.858 \\
\hline

Urban Dataset 3 & Prior
& 3.376 & 4.726 & 7.294 & 8.038 & 10.792 & 90.911 \\

& Without diffraction
& \textbf{2.482} & 4.805
& 5.828 & 6.334 & 10.293 & 45.632 \\

& Uniform material
& 2.482 & 4.833
& 5.832 & 6.338 & 10.291 & 45.631 \\

& Without vegetation
& 2.536 & 4.860 & 5.917 & 6.438 & 10.448 & 45.637 \\

& Without shared DD
& 2.485 & 4.816 & 5.841 & 6.348 & 10.342 & 45.636 \\

& Proposed
& 2.483 & \textbf{4.805}
& \textbf{5.827} & \textbf{6.334}
& \textbf{10.278} & \textbf{45.631} \\
\hline

UrbanV2X & Prior
& 5.999 & 9.340 & 23.542 & 24.294 & 32.776 & 37.159 \\

& Without diffraction
& 4.374 & 7.519 & 10.626 & 11.491 & 21.396 & 25.638 \\

& Uniform material
& 4.173 & 7.264 & 10.528 & 11.325 & 21.443 & 25.388 \\

& Without vegetation
& 4.168 & 6.453 & 10.815 & 11.590 & 21.478 & 25.400 \\

& Without shared DD
& \textbf{3.820} & 7.579 & 24.583 & 24.878 & 40.280 & 40.641 \\

& Proposed 
& 4.257 & 7.320
& \textbf{10.467} & \textbf{11.300}
& \textbf{21.337} & \textbf{25.233} \\
\hline

\end{tabular}
\end{table*}

The ablation results in Table~\ref{tab:position_ablation} and Fig.~\ref{fig:position_ablation} demonstrate the effectiveness of the complete proposed framework. The proposed method achieves the lowest  3D RMSE across all four datasets. Although the impact of individual components on positioning accuracy varies depending on scenes, removing a single component will generally reduce positioning accuracy.

On Urban Dataset 1, the proposed method achieves the lowest H RMSE, 3D RMSE, and 3D MAX among the configurations evaluated in the ablation study. The most significant improvement comes from modeling shared double-difference (DD) correlations. Compared with the ablation without shared-DD modeling in \eqref{eq:reference_integral}, the proposed method reduces 3D RMSE and 3D MAX by 6$\%$ and 18$\%$, respectively.
On Urban Dataset 2, the proposed method achieves the lowest H RMSE and 3D RMSE. The ablation results show that vegetation modeling provides the most significant improvement, reducing H RMSE and 3D RMSE by 10$\%$ and 13$\%$, respectively.
On Urban Dataset 3, the proposed method achieves the lowest 3D RMSE and 3D MAX. Vegetation modeling again provides a clear improvement. Compared with the prior solution, 3D MAX is reduced by 45 m, while the 3D RMSE decreases by 21$\%$. This dataset covers an area with densely distributed high rise buildings, where frequent NLOS reception and multipath propagation can introduce large pseudorange biases and extreme positioning errors. The proposed propagation-conditioned pseudorange error model effectively mitigates these effects and reduces the maximum positioning error.
On the UrbanV2X dataset, the proposed method also achieves the lowest 3D RMSE and 3D MAX. Modeling shared-DD correlations provides the largest improvement, reducing these two metrics by 54.6$\%$ and 38$\%$, respectively, compared with the corresponding ablation.

Overall, the ablation results indicate that shared-DD correlation modeling and vegetation modeling provide the largest improvements in positioning performance. Diffraction modeling and material information also contribute to positioning accuracy, although their effects are relatively smaller.
Overall, the experiments show that the proposed method achieved the best or one of the best overall RMSE values across all four datasets. These results demonstrate the effectiveness of propagation model effects including diffraction, vegetation and material and shared DD correlations in achieving robust urban GNSS positioning.

\textit{Limitations and future work:}
Several limitations remain in the evaluation. 
The current multipath error model uses fixed empirical parameters for material-dependent reflection and vegetation attenuation. Some parameters of the non-Gaussian error distribution model are also predefined. The sliding-window estimator combines observations over time, but these parameters are not updated online. Future work will use historical observations to adaptively estimate both the propagation-model parameters and the non-Gaussian distribution parameters. This may improve the model's adaptability to changing environmental conditions and scene-dependent error characteristics.

The present ray-tracing model considers only single-bounce specular reflections and static objects. Although higher-order reflections generally undergo greater attenuation, some multi-bounce paths may remain relevant in dense urban canyons. Dynamic objects, such as moving double-decker buses, may also cause temporary signal blockage and reflections. Future work will consider multiple reflections and dynamic objects to improve propagation-state classification and abnormal ranging error modeling.

\section{CONCLUSION}\label{CONCLUSION}

This paper presents a camera-based 3DMA GNSS framework for improving positioning accuracy in complex urban environments. The proposed framework integrates visual 3D reconstruction, semantic material segmentation, ray tracing, and non-Gaussian error modeling. A hierarchical segmentation strategy is developed to identify glass and masonry surfaces. The reconstructed geometry and material information are then used to model different GNSS propagation states, including LOS, diffraction, reflection, and vegetation attenuation. These propagation characteristics are incorporated into a non-Gaussian observation-error model. A sliding-window estimator further accounts for shared DD error and material uncertainties.

Experiments using real-vehicle urban datasets and UrbanV2X demonstrate improved anomalous-observation detection, heavy-tailed error modeling, and positioning accuracy. The proposed method achieves the lowest 3D root-mean-square error among the compared positioning methods across all evaluated datasets, with up to a 75.2$\%$ reduction relative to the prior solution. Ablation studies further demonstrate the benefits of material-dependent propagation modeling, diffraction modeling, vegetation attenuation, and explicit modeling of shared reference-satellite correlations, highlighting their contributions to robust urban GNSS/INS navigation.

The current framework uses fixed empirical parameters for material-dependent reflection, vegetation attenuation, and some non-Gaussian error distributions. Future work will focus on adapting these parameters using historical observations. Further experiments will also investigate the robustness of the framework under more diverse urban environments and propagation conditions.
\printcredits

\section*{Declaration of generative AI and
AI-assisted technologies in the manuscript
preparation process}

During the preparation of this manuscript,
the authors used ChatGPT (OpenAI) to improve
the English language, sentence structure,
and readability throughout the manuscript.
The authors reviewed and edited the content
as needed and take full responsibility for
the content of the published article.

\bibliographystyle{elsarticle-num}

\bibliography{cas-refs}



\end{document}